%% file: iclr2027_conference.tex
\documentclass{article} % For LaTeX2e
\usepackage{iclr2027_conference,times}

\input{math_commands.tex}

\usepackage{hyperref}
\usepackage{url}
\usepackage{amssymb,dsfont,booktabs,multirow,graphicx}
\usepackage{caption,subcaption,diagbox}

\title{CoReSep: Input Composition for Unifying Speech Separation and Target Speaker Extraction with a Pretrained Speech Foundation Model}
\author{Jun Gao\textsuperscript{1,2}, Xiaobin Rong\textsuperscript{1,2}, Dahan Wang\textsuperscript{1,2}, Yushi Wang\textsuperscript{1,2}, Wentao Hua\textsuperscript{1,2}, \\
\textbf{Yifei Yang\textsuperscript{1,2}, Chengwei Liu\textsuperscript{3}, Jing Lu\textsuperscript{1,2}\thanks{Corresponding author.}} \\
\textsuperscript{1}Key Laboratory of Modern Acoustics, Nanjing University, Nanjing, China \\
\textsuperscript{2}NJU-Horizon Intelligent Audio Lab, Horizon Robotics, Beijing, China \\
\textsuperscript{3}Qwen Business Unit of Alibaba, Hangzhou, China \\
\texttt{\{jun.gao, xiaobin.rong, dahan.wang\}@smail.nju.edu.cn} \\
\texttt{\{yushi.wang, wentao.hua, yifei.yang\}@smail.nju.edu.cn} \\
\texttt{liuchengwei.lcw@alibaba-inc.com, lujing@nju.edu.cn}
}

\newcommand{\sys}{CoReSep}
\iclrfinalcopy % Uncomment for camera-ready version, but NOT for submission.
\begin{document}

\maketitle

\begin{abstract}
Speech separation (SS) and target speaker extraction (TSE) share the same underlying goal of disentangling overlapping speakers, providing a natural basis for unified modeling.
However, existing unified systems either extend acoustically driven separation backbones with speaker-selection mechanisms, tying source attribution primarily to acoustic evidence, or adopt single-stream language-model generation that requires repeated inference for multi-speaker SS without explicit cross-stream coordination.
To address these limitations, we introduce CoReSep, a unified SS and TSE system built around two key ideas. First, separation is performed by a pretrained speech foundation model (SFM) itself, whose contextual prior provides high-level constraints on source attribution beyond acoustic evidence alone. Second, a novel input composition mechanism enables joint multi-stream modeling by specifying each task entirely through the input: replicating the mixture representation instantiates multiple jointly decoded streams for SS, whereas prefixing an enrollment representation anchors the single output stream to the target speaker for TSE.
In this way, a standard single-stream SFM serves as the unified separator without architectural modification.
A conditional flow-matching module then restores acoustic detail by conditioning on both the separated representation and the mixture Mel spectrogram, after which a vocoder reconstructs the waveform.
Experimental results demonstrate that CoReSep outperforms previous task-specific and unified systems in linguistic integrity on both SS and TSE, while maintaining competitive perceptual quality.
On Libri2Mix, it achieves differential word error rates (dWERs) of 0.85\%/3.65\% for SS and 1.22\%/3.93\% for TSE on the Mix-Clean/Mix-Both subsets, respectively.
It also maintains its advantage over a strong discriminative SS baseline on three- and four-speaker mixtures and outperforms it on all metrics on EchoSet, whose reverberation and random overlap ratios are closer to real-world conditions.
Code and audio samples are available online.\footnote{\urlstyle{same}\url{https://github.com/Toujours777/CoReSep}}
% It also maintains its advantage over TF-GridNet on three- and four-speaker mixtures and outperforms it on all SS metrics on EchoSet, whose noise, reverberation, and random overlap ratios are closer to real-world conditions.
\end{abstract}

\section{Introduction}
\label{introduction}

Humans effortlessly attend to a single voice in a crowded room, a phenomenon known as the cocktail party effect~\citep{bronkhorst2015cocktail}. Machines approach this through two lines of work: speech separation (SS),\footnote{In this work, we focus on monaural blind speech separation.} which recovers all constituent sources without prior knowledge of their identities~\citep{convtasnet,sepformer}, and target speaker extraction (TSE), which recovers a designated speaker given auxiliary cues such as an enrollment utterance~\citep{delcroix2018single,spex+}.
Although both tasks address the same problem of disentangling speakers from overlapping speech, they have evolved under different conditioning assumptions, resulting in distinct formulations and architectures.
% This division is limiting in practice, since real-world conversations reveal neither how many speakers are active nor whether a target-speaker enrollment is available, which motivates a single model that accommodates both tasks.
This division is limiting in practice, since in real-world applications the number of active speakers is often unknown and a target-speaker enrollment may or may not be available, which motivates a single model that accommodates both tasks.

Existing unified approaches largely build on conventional separation architectures with speaker-selection mechanisms that accommodate task-dependent output structures: a single stream conditioned on a target cue for TSE, and multiple streams for SS, either a fixed number~\citep{ochiai2019unified} or a variable number~\citep{saijo2023single,chetupalli2024unified,wang2026use} estimated by an encoder-decoder-based attractor (EDA) module~\citep{eda}.
However, these frameworks operate directly on waveforms or time-frequency features and are typically optimized with signal-level objectives such as the scale-invariant signal-to-distortion ratio (SI-SDR)~\citep{leroux2019sdr}.
% Source assignment therefore tends to rely primarily on acoustic evidence, leaving these models susceptible to \textit{source attribution errors}, including interference leakage, target omission, and within-utterance speaker swaps.
These models therefore tend to attribute sources primarily based on acoustic evidence, leaving them susceptible to \textit{source attribution errors}, including interference leakage, target omission, and within-utterance speaker swaps.
Such failures have also been reported for task-specific SS and TSE systems built on the same acoustically driven paradigm~\citep{speakerconfusion,targetconfusion,speakerswap}, particularly when competing speakers have similar vocal characteristics, the target cue is unreliable, or the mixture is heavily corrupted by noise.

To mitigate these errors, recent studies have begun to incorporate phonetic or semantic information into SS and TSE, typically through representations from self-supervised speech foundation models (SFMs) such as HuBERT~\citep{HuBERT} and WavLM~\citep{WavLM}.
Since speech content evolves coherently over time, such information can in principle constrain source attribution where acoustic evidence alone is ambiguous.
Some approaches use continuous SFM representations as inputs or conditioning signals~\citep{ssltse,asai2026geneses}.
Others adopt language models (LMs) over discrete speech tokens, such as SFM-derived tokens and neural codec tokens, and have shown promise for both TSE~\citep{tselm,gentse,metis} and SS~\citep{slmss}.
The flexible sequence-modeling capability of LMs further enables general-purpose systems such as LLaSE-G1~\citep{llaseg1} and UniSE~\citep{unise}, which support TSE, SS, and other speech front-end tasks within a single model.

However, two limitations remain.
First, these LM-based unified systems realize SS through recursive inference, extracting one speaker at a time conditioned on previous outputs. This is susceptible to error propagation across passes and prevents joint modeling of multiple output streams; moreover, these systems have so far been evaluated only on two-speaker mixtures. The capacity of sequence models to decode multiple coordinated streams in a single pass thus remains largely unexplored for unified SS and TSE.
% Second, SFMs are typically used as feature or token extractors, with separation delegated to a downstream model. This leaves their contextual modeling capacity largely outside the separation process.
% PASE~\citep{PASE} refers to this pretrained contextual modeling capacity of WavLM as \emph{phonological priors} and demonstrates its effectiveness as a high-level constraint for preserving linguistic content in speech enhancement. Leveraging such priors for SS and TSE, however, is not straightforward.
% Second, SFMs are typically used as feature or token extractors, with separation delegated to a downstream model. This leaves their contextual priors, instilled by pretraining, largely outside the separation process.
Second, SFMs typically serve as feature or token extractors for a downstream separator, leaving their pretrained contextual prior largely outside the separation process.
% PASE~\citep{PASE} termed such a prior in WavLM the \emph{phonological prior}, as it primarily arises from the contextual modeling of phonetic patterns. The phonological prior has been shown to provide an effective high-level constraint for preserving linguistic content in speech enhancement.
PASE~\citep{PASE} refers to this prior in WavLM as the \emph{phonological prior}, as it arises primarily from contextual modeling of phonetic patterns, and shows it to be an effective high-level constraint for preserving linguistic content in speech enhancement.
Extending this prior to SS and TSE, however, is not straightforward.
% A standard pretrained SFM is designed for single-stream sequence modeling: it provides no explicit mechanism for incorporating a target-speaker enrollment in TSE or for jointly producing multiple speaker streams in SS. Consequently, adapting the SFM itself to these tasks would normally require task-specific architectural modifications, limiting the direct use of its pretrained prior.
A standard SFM is designed for single-stream sequence modeling, with no explicit mechanism for incorporating target-speaker enrollment in TSE or jointly producing multiple streams in SS.
Consequently, adapting the SFM itself would typically require task-specific architectural modifications, limiting direct use of its pretrained prior.

To address these limitations, we introduce \textbf{CoReSep}, a unified system for SS and TSE built around a novel \textit{input composition} mechanism to adapt a pretrained SFM for adaptive-stream modeling. 
Without introducing task-specific modules, CoReSep configures the two tasks entirely through the input: replicating the mixture representation instantiates multiple jointly decoded streams in a single pass for SS, whereas prefixing an enrollment representation anchors the single output stream to the target speaker for TSE.
% For SS, surplus streams are trained to predict silence when fewer speakers are present, removing the need for an external speaker-counting module.
For SS, surplus streams are trained to predict silence, removing the need for an external speaker-counting module.
This formulation enables the pretrained SFM itself to serve as the separator, allowing its phonological prior to provide high-level constraints on source attribution beyond acoustic evidence alone.
% As the SFM produces separated representations that primarily capture phonetic information~\citep{Comparative_layerwise_SSL_analysis,PASE}, a conditional flow-matching (CFM) module is used to recover fine-grained acoustic details needed for high-fidelity waveform reconstruction. Conditioned on both the separated representation and the mixture Mel spectrogram, the CFM generates the Mel spectrogram of the corresponding separated source, which is subsequently converted into a waveform by a pretrained Mel vocoder~\citep{stupase}.
Since the separated SFM representations primarily capture phonetic information~\citep{Comparative_layerwise_SSL_analysis,PASE}, a conditional flow-matching (CFM) module recovers the fine-grained acoustic details needed for high-fidelity reconstruction. Conditioned on both the separated representation and the mixture Mel spectrogram, the CFM generates the Mel spectrogram of the corresponding source, which a pretrained Mel vocoder then converts into a waveform.
%Ablation studies further validate the proposed design. Compared with training the same separator from scratch, initializing it from the pretrained SFM substantially reduces source attribution errors. Under the same pretrained initialization and supervision, joint decoding through input composition also consistently outperforms a multi-head decoder, indicating a more effective way to leverage these priors for separation and extraction.
Our main contributions are as follows:
\begin{itemize}
\item \textbf{Input-Composition-Based Unified Modeling}: We introduce a general input-composition mechanism that enables encoder-only sequence models to unify SS and TSE without architectural modification, while supporting adaptive-stream outputs and joint multi-stream modeling.
% \item \textbf{SFM-Based Separation with Phonological Priors}: Our formulation enables a pretrained SFM to serve directly as the separator, allowing its phonological prior to provide high-level constraints on source attribution.
% \item \textbf{SFM-Based Separation with Phonological Prior}: A pretrained SFM serves directly as the separator, bringing its phonological prior into the separation process as a high-level constraint on source attribution.
\item \textbf{SFM-Based Separation with Phonological Prior}: We leverage a pretrained SFM directly as the separator, bringing its phonological prior into the separation process as a high-level constraint on source attribution, rather than treating the SFM merely as a feature or token extractor.
% \item \textbf{Strong Empirical Performance}: CoReSep achieves the best linguistic integrity among task-specific and unified systems on both SS and TSE, with dWERs of 0.85\%/3.65\% for SS and 1.22\%/3.93\% for TSE on the mix-clean/mix-both subsets of Libri2Mix.
% \item \textbf{Strong Empirical Performance}: CoReSep achieves the best linguistic integrity among task-specific and unified systems on both SS and TSE, with dWERs of 0.85\%/3.65\% for SS and 1.22\%/3.93\% for TSE on the mix-clean/mix-both subsets of Libri2Mix, and outperforms TF-GridNet on all metrics for SS on the more realistic, reverberant EchoSet.
% \item \textbf{Strong Empirical Performance}: CoReSep achieves the best linguistic integrity among task-specific and unified systems on both tasks, with dWERs of 0.85\%/3.65\% (SS) and 1.22\%/3.93\% (TSE) on the Libri2Mix mix-clean/mix-both subsets, and on the more realistic, reverberant EchoSet, it outperforms TF-GridNet on all SS metrics.
\item \textbf{Strong Empirical Performance}: CoReSep achieves the best linguistic integrity among task-specific and unified systems on both tasks, with dWERs of 0.85\%/3.65\% (SS) and 1.22\%/3.93\% (TSE) on the Libri2Mix Mix-Clean/Mix-Both subsets.
% On three- and four-speaker mixtures, a single CoReSep model outperforms TF-GridNet trained for each speaker count in linguistic integrity, and on the more realistic EchoSet, it outperforms TF-GridNet on all SS metrics.
This advantage extends to three- and four-speaker mixtures, where a single model outperforms baselines trained separately for each speaker count, and to the more realistic EchoSet, where it surpasses TF-GridNet on all metrics.
\end{itemize}

\section{Related Work}
\label{sec:related}
\subsection{Task-Specific Speech Separation and Target Speaker Extraction}

Blind SS typically pairs a fixed number of output heads with permutation-invariant training (PIT)~\citep{pit,upit}, with progress driven largely by increasingly capable time-domain and time-frequency backbones~\citep{convtasnet,sepformer,tfgridnet,mossformer2}. Unknown speaker counts are handled by recursive extraction~\citep{takahashi2019recursive}, attractor-based decoding~\citep{septda}, or fixed-size outputs trained to emit silence for absent sources~\citep{fuss}.
TSE methods differ mainly in how the enrollment cue is injected: speaker-embedding-based methods fuse a fixed-length embedding from a jointly trained or pretrained speaker encoder into a separation backbone~\citep{spex+,xtfgridnet}, whereas speaker-embedding-free methods retain the enrollment as a sequence, attending to it via cross-attention~\citep{usef,solospeech} or prepending it to the mixture so that conditioning emerges within a single network~\citep{flowtse,meanflowtse}.

Across both tasks, most existing systems remain acoustically driven, separating sources in waveform, spectrogram, or acoustic-latent spaces; SFM-based approaches introduce continuous features or discrete tokens to provide higher-level information beyond local acoustics~\citep{superbsg,ssltse,asai2026geneses,tokensplit,slmss,tselm,gentse,metis}.
In these approaches, the SFM serves mainly as a representation extractor, while a downstream model is responsible for separating the mixture in the SFM representation space. However, such mixture representations may deviate from the desired phonetic properties that the downstream model seeks to exploit and may not be easily disentangled into individual sources.
PASE~\citep{PASE} instead adapts the SFM itself to directly produce target representations under its phonological prior, outperforming approaches that delegate enhancement to a downstream model. CoReSep extends this idea to SS and TSE through a novel input-composition mechanism that enables both tasks within the same pretrained architecture.

\subsection{Unified Speech Separation and Target Speaker Extraction}

Conventional unified systems build on a blind separation backbone that outputs a fixed~\citep{ochiai2019unified} or estimated~\citep{saijo2023single,chetupalli2024unified,wang2026use} number of streams for SS, and add a dedicated module that uses the target cue to obtain the target stream for TSE. \citet{wang2026use} further extend this paradigm to universal sound separation, using text, visual, and sound-tag cues. Like most task-specific systems above, these approaches remain acoustically driven.

Other approaches specify sources through conditioning inputs rather than a dedicated extraction module.
GMSDI~\citep{postolache2024generalized}, developed for music, supports non-recursive joint separation and single-source extraction, but performs both at inference time through iterative posterior sampling with a text-conditioned diffusion model that specifies each source via a text embedding. Such text cues suit sources of distinct categories (e.g., instruments) but are ill-suited to distinguishing speakers within the same speech category; by contrast, CoReSep is trained directly for separation and requires no source descriptions.
From the perspective of input formulation, TUSS~\citep{tuss} is structurally closer to CoReSep: it prepends learnable prompts to the encoded mixture and jointly models them with a Transformer. However, its prompts denote source categories rather than speaker identities, and therefore cannot specify an enrolled target speaker for TSE.

LM-based general-purpose systems such as LLaSE-G1~\citep{llaseg1} and UniSE~\citep{unise} cast both SS and TSE as conditional generation. They naturally support enrollment-conditioned extraction, but perform SS recursively, extracting one speaker per pass conditioned on previously extracted speech.
CoReSep departs from all these lines: for SS, all streams are decoded jointly in a single forward pass, each from its own copy of the mixture representation, whereas TSE is specified solely by prepending an enrollment representation, without a selection module, text or category prompt, or task token.

\begin{figure}[t]
    \centering
    \includegraphics[width=\linewidth]{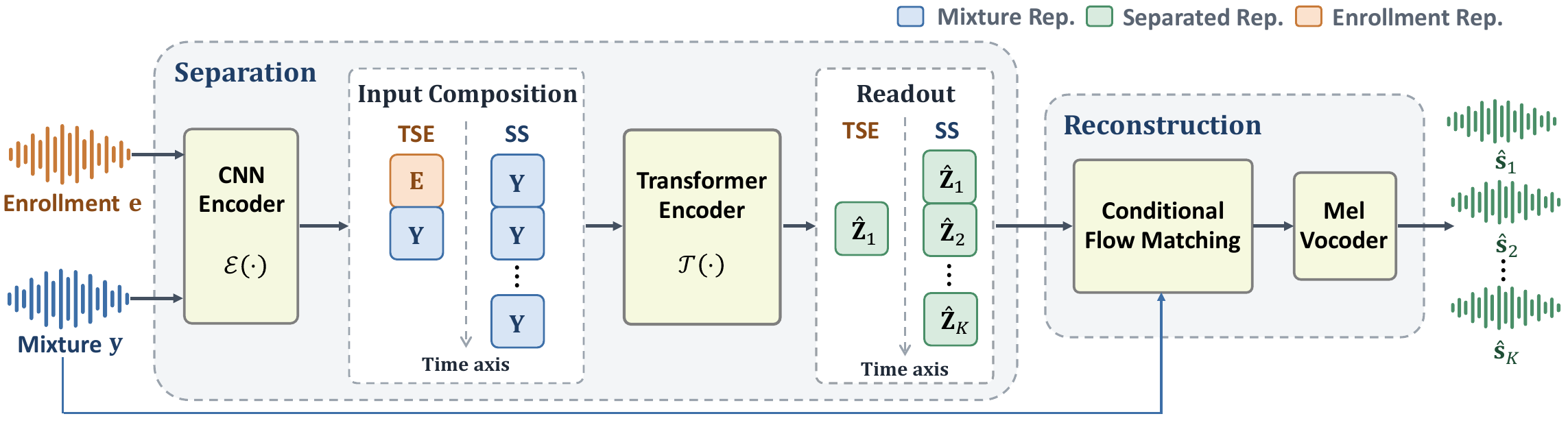}
    \caption{Overall framework of CoReSep. Rep. denotes representation.}
    \label{fig:framework}
\end{figure}

\section{Method}
\subsection{Overall Architecture}

CoReSep consists of two main components: a \textit{separation} module and a \textit{reconstruction} module, as illustrated in Figure~\ref{fig:framework}. The separation module, termed the separator, is built on the speech foundation model WavLM, which comprises a convolutional neural network (CNN) encoder and a Transformer encoder. The CNN encoder encodes the mixture and, when available, the enrollment utterance into continuous representations, which are then composed into a single input sequence according to the task, either TSE or SS. The Transformer processes this sequence in a single forward pass and performs separation or extraction internally. Its output is subsequently sliced according to the input composition structure to obtain the separated representations.
The reconstruction module consists of a CFM module followed by a pretrained Mel vocoder.
% Conditioned on the separated representations and mixture Mel spectrogram, the CFM generates Mel spectrograms of each separated stream, which are then converted into waveforms by the vocoder. Training is performed in two stages: the separator is trained first, after which the reconstruction module is optimized with the separator kept frozen.
Conditioned on the separated representations and the mixture Mel spectrogram, the CFM generates the Mel spectrogram of each separated stream, which is then converted into a waveform by the vocoder. Training is performed in two stages: the separator is trained first, after which the CFM module is trained with the separator kept frozen.

\subsection{Problem Formulation}
Let $\mathbf{y}=\sum_{i=1}^{N}\mathbf{s}_i+\mathbf{n}\in\mathbb{R}^{L}$ denote a mixture of $N$ speech sources and additive noise, and let $\mathbf{e}\in\mathbb{R}^{L_e}$ be an enrollment utterance of a target speaker.
% We formulate both SS and TSE as estimating a set of output streams $\{\hat{\mathbf{s}}_k\}_{k=1}^{K}$ from $\mathbf{y}$.
We formulate both SS and TSE as estimating a set of output streams $\{\hat{\mathbf{s}}_k\}_{k=1}^{K}$ from $\mathbf{y}$, together with $\mathbf{e}$ in TSE.
SS recovers all active sources without prior knowledge of their identities. The model may instantiate $K\geq N$ output streams, where the $K-N$ surplus streams are assigned to silence.
TSE recovers only the source corresponding to the speaker specified by $\mathbf{e}$, so $K=1$ and the single stream is tied to the target speaker.

\subsection{Input-Composition-Based Separation and Extraction}
\label{sec:composition}

\paragraph{CNN encoding.}
To compose the mixture and the enrollment into a single sequence, both must first be expressed in a common representation space.
We obtain this space from the CNN encoder $\mathcal{E}(\cdot)$ of the SFM, including its projection to the Transformer dimension $D$, which encodes both inputs with shared parameters: $\mathbf{Y}=\mathcal{E}(\mathbf{y})\in\mathbb{R}^{T\times D}$ and $\mathbf{E}=\mathcal{E}(\mathbf{e})\in\mathbb{R}^{T_e\times D}$.
Prior analyses~\citep{WavLM,Comparative_layerwise_SSL_analysis} have shown that these CNN-encoded representations retain rich acoustic information, including speaker characteristics, so the enrollment can serve as a speaker cue in the same form as the mixture.
% As a result, no separate speaker encoder is needed, and $\mathbf{Y}$ and $\mathbf{E}$ can be concatenated directly as input to the Transformer without additional representation alignment.
As a result, $\mathbf{Y}$ and $\mathbf{E}$ can be concatenated directly as input to the Transformer, without a separate speaker encoder or additional representation alignment.
The enrollment also remains a sequence of frame-level representations rather than being pooled into a fixed-dimensional speaker embedding, so the Transformer can attend to it frame by frame.

\paragraph{Input composition.}
% A standard pretrained SFM is designed for single-stream sequence modeling, mapping one input sequence to one output sequence, whereas SS requires multiple output streams and TSE requires enrollment conditioning. Accommodating either through task-specific output heads or fusion modules would not enable the SFM itself to jointly model multiple streams, instead leaving multi-stream modeling to the added components and potentially limiting the effective use of its pretrained contextual prior.
A standard pretrained SFM maps one input sequence to one output sequence, whereas SS requires multiple output streams and TSE requires enrollment conditioning. Accommodating these through task-specific output heads or fusion modules would leave multi-stream modeling and speaker conditioning to the added components rather than the SFM itself, potentially limiting the effective use of its pretrained contextual prior.
In contrast, our \emph{input composition} specifies the output structure of each task entirely through the input sequence, allowing the SFM itself to produce the required output streams.
It relies only on a generic property of the Transformer encoder: its output is frame-aligned with its input, with each input frame yielding exactly one output frame. Consequently, multiple streams can be packed into a single sequence along the time dimension, where each dedicated segment directly maps to an individual output stream.
For SS, we concatenate $K$ copies of $\mathbf{Y}$ to instantiate $K$ output streams; for TSE, we prefix $\mathbf{Y}$ with $\mathbf{E}$ to form a single stream conditioned on the target speaker:
\begin{equation}
\label{eq:composition}
\mathbf{X}_{\mathrm{SS}} = [\,\underbrace{\mathbf{Y};\dots;\mathbf{Y}}_{K}\,]\in\mathbb{R}^{KT\times D},
\qquad
\mathbf{X}_{\mathrm{TSE}} = [\,\mathbf{E};\mathbf{Y}\,]\in\mathbb{R}^{(T_e+T)\times D},
\end{equation}
where $[\cdot ; \cdot]$ denotes concatenation along the time axis.
The two tasks thus differ only in the composed input, and the separator retains exactly the architecture of the pretrained SFM, with no newly initialized component. It can therefore be initialized entirely from the pretrained weights, and a single set of parameters serves both tasks. Moreover, since no parameter is tied to a particular stream, the number of output streams is determined by the input alone.

\paragraph{Transformer modeling and readout.}
Input composition arranges the streams but does not itself separate them. Separation and extraction are instead performed by the Transformer's contextual modeling over the composed sequence, $\mathbf{H}=\mathcal{T}(\mathbf{X})$, without any explicit separation or speaker-selection head.
In TSE, the mixture segment can attend to the preceding enrollment segment, from which it obtains the target-speaker information needed for extraction.
In SS, each copy of $\mathbf{Y}$ can attend to all other copies, so each stream is computed from its own copy of the mixture while having access to the other streams. All streams are thus decoded jointly in a single forward pass, rather than being extracted one speaker per pass or read out by multiple heads from a shared encoding of the mixture.
Although the copies are identical in content, they occupy distinct positions relative to one another and to the sequence boundaries. Since composition is applied after the CNN encoder, this positional information is introduced only in WavLM's Transformer, through its convolution-based relative position embedding and gated relative position bias, which operate on the composed sequence and thus make the copies distinguishable without external stream identifiers or delimiters.
% Position alone, however, does not determine which speaker each copy corresponds to; this is learned through training with the permutation-invariant objective.
Position alone, however, does not determine which speaker each copy corresponds to; this is learned through the permutation-invariant objective described below.
% Notably, the entire separator is initialized from the pretrained WavLM, separation and extraction are learned by fine-tuning the contextual modeling acquired during pretraining rather than training from scratch. This allows its phonological prior to act directly on both tasks, constraining each stream beyond acoustic evidence alone.
% Notably, the entire separator is initialized from the pretrained WavLM, so separation and extraction are learned by fine-tuning it rather than by training from scratch. The separator thereby inherits the contextual modeling capacity acquired during pretraining, allowing WavLM's phonological prior to act directly on both tasks and constrain each stream beyond acoustic evidence alone.
Because the separator is fine-tuned from the pretrained WavLM rather than trained from scratch, it inherits the contextual modeling capacity acquired during pretraining, allowing WavLM's phonological prior to act directly on both tasks and constrain each stream beyond acoustic evidence alone.
Finally, since $\mathbf{H}$ is frame-aligned with $\mathbf{X}$, readout reduces to slicing: the separated representation $\hat{\mathbf{Z}}_k\in\mathbb{R}^{T\times D}$ of stream $k$ is taken from the positions occupied by its copy of $\mathbf{Y}$, and the outputs at the enrollment positions are discarded in TSE. Each $\hat{\mathbf{Z}}_k$ is therefore time-aligned with the mixture and can be supervised directly with frame-level targets.

% \paragraph{Stream assignment and training objective.}
\subsection{Stream Assignment and Training Objective}
\label{sec:assignment}
% Since the separator outputs representations rather than waveforms, we supervise it in the same representation space, with targets provided by a frozen copy of the pretrained WavLM.
% For each clean source $\mathbf{s}_k$, the target $\mathbf{Z}_k\in\mathbb{R}^{T\times D}$ is its final-layer representation, i.e., taken from the same layer at which the separator produces $\hat{\mathbf{Z}}_k$.
% In SS, two further issues arise: a mixture may contain only $N\leq K$ active speakers, and the output streams carry no predefined order.
Since the separator outputs representations rather than waveforms, we supervise it in the same representation space, with targets provided by a frozen copy of the pretrained WavLM: for each clean source $\mathbf{s}_i$, the target $\mathbf{Z}_i\in\mathbb{R}^{T\times D}$ is its final-layer representation, matching the layer at which $\hat{\mathbf{Z}}_k$ is produced.
In SS, two further issues arise: a mixture may contain fewer active speakers than streams ($N<K$), and the output streams carry no predefined order.

% For the former, the target set is padded to $K$ entries with a silence target $\mathbf{Z}_{\varnothing}$, i.e., $\mathbf{Z}_k=\mathbf{Z}_{\varnothing}$ for $k=N+1,\dots,K$, where $\mathbf{Z}_{\varnothing}$ is obtained by passing an all-zero waveform through the same frozen model. Since $\mathbf{Z}_{\varnothing}$ lies in the same space as the speech targets, it requires no separate loss formulation.
% For the latter, we match the $K$ streams to the $K$ targets by utterance-level PIT~\citep{upit}, minimizing the mean squared error (MSE) under the best assignment:
For the former, the target set is padded to $K$ entries with a silence target $\mathbf{Z}_{\varnothing}$, i.e., $\mathbf{Z}_i=\mathbf{Z}_{\varnothing}$ for $i=N+1,\dots,K$, where $\mathbf{Z}_{\varnothing}$ is obtained by passing an all-zero waveform through the same frozen model. Since $\mathbf{Z}_{\varnothing}$ lies in the same space as the speech targets, it requires no separate loss formulation.
For the latter, we match the $K$ streams to the $K$ targets by utterance-level PIT~\citep{upit}, minimizing the mean squared error (MSE) under the best assignment:
\begin{equation}
\mathcal{L}=\min_{\pi}\;\frac{1}{KTD}\sum_{k=1}^{K}
\big\lVert\hat{\mathbf{Z}}_k-\mathbf{Z}_{\pi(k)}\big\rVert_{F}^{2},
\end{equation}
where $\pi$ ranges over all permutations of $\{1,\dots,K\}$.
In TSE, the single stream is already tied to the enrolled speaker, so the loss reduces to the MSE against that speaker's target without permutation search. Both tasks are therefore trained jointly under a single objective.
When the speaker count is unknown, it can be read off from the decoded streams (Appendix~\ref{app:count}).

\subsection{Reconstruction}
\label{sec:recon}
% Although the separator effectively separates representations, these final-layer features predominantly retain phonetic information while lacking the low-level acoustic details—such as speaker timbre—necessary for faithful waveform reconstruction. To bridge this gap and preserve speaker similarity, we introduce a reconstruction module to recover these fine-grained acoustic properties.
% Specifically, reconstruction is performed using a CFM module followed by a pretrained Mel vocoder.
% The CFM module is conditioned on both the separated representation $\hat{\mathbf{Z}}_k$ and the mixture Mel spectrogram, with the former providing the semantic content of the target stream and the latter supplying acoustic details to preserve speaker characteristics. It predicts the Mel spectrogram of the target stream, which is then converted into a waveform by the vocoder.
Although the separator effectively separates the sources in the representation space, these final-layer features predominantly retain phonetic information and lack the low-level acoustic details, such as speaker timbre, needed for faithful waveform reconstruction. The reconstruction module recovers these fine-grained acoustic properties using a CFM module followed by a pretrained Mel vocoder.
The CFM module is conditioned on both the separated representation $\hat{\mathbf{Z}}_k$ and the mixture Mel spectrogram, with the former providing the phonetic content of the target stream and the latter supplying the acoustic details needed to preserve speaker characteristics. It predicts the Mel spectrogram of the target stream, which is then converted into a waveform by the vocoder.

In the second training stage, the CFM module is trained on top of the frozen separator with the same objective and masked-infilling scheme as SenSE~\citep{sense} and StuPASE~\citep{stupase}, minimizing the MSE between the predicted and target velocities within the masked region.
The stream-to-source assignment is determined by applying the PIT matching of Section~\ref{sec:assignment} to the frozen separator's outputs and is kept fixed, so no permutation search is required in the CFM loss. Streams assigned to $\mathbf{Z}_{\varnothing}$ are excluded from CFM training.
% Within this stage, the CFM module is trained on top of the frozen separator using the same objective and the masked-infilling scheme as in SenSE~\citep{sense} and StuPASE~\citep{stupase}. The objective minimizes the MSE between the predicted and the target velocities within the masked region.
% Notably, the stream-to-source assignment of Section~\ref{sec:assignment} is computed once from its outputs and kept fixed, so no permutation search is required during reconstruction training. Streams assigned to $\mathbf{Z}_{\varnothing}$ are excluded from CFM training.
% Notably, the target source for each stream is fixed according to the assignment rule in Section~\ref{sec:assignment}, with the assignment computed once from the frozen separator outputs. Surplus streams assigned to silence $\mathbf{Z}_{\varnothing}$ are excluded from CFM training. Therefore, no permutation search is required in the reconstruction optimization.
%Both stages are thus framed as squared-error regression: the separator predicts continuous representations, while the reconstruction module predicts the flow-matching velocity field. Section~\ref{sec:where} measures how the separator and the back-end divide the work.

\section{Experiments}

\subsection{Experimental Setup}
\label{sec:setup}

\textbf{Data.}
Training mixtures are generated on the fly~\citep{wavesplit} using speech from LibriSpeech~\citep{librispeech} (\texttt{train-clean-100/360} and \texttt{train-other-500}, totaling about 1{,}000~h).
Each interferer is scaled independently to a signal-to-interference ratio (SIR) drawn from $\mathcal{U}[-5,5]$~dB relative to the target.
With a probability of 0.5, WHAM!~\citep{wham} noise is additionally mixed in at an SNR sampled from $\mathcal{U}[-5,10]$~dB.
Evaluation uses the \texttt{mix-clean} and \texttt{mix-both} test sets of Libri2Mix and Libri3Mix~\citep{librimix} under the \texttt{min} setting, and a Libri4Mix test set constructed with the official generation scripts extended to four sources.
% For a condition closer to real-world scenarios, we additionally evaluate on the EchoSet~\citep{echoset} test set, which features realistic reverberation and random overlap ratios.
We additionally evaluate on the EchoSet~\citep{echoset} test set, whose noise, realistic reverberation, and random overlap ratios make it closer to real-world conditions.
All audio is at 16~kHz. Mixing, cropping, and enrollment details are provided in Appendix~\ref{app:data}.

\textbf{Baselines.}
We compare CoReSep with three groups of baselines. The TSE-specific systems are USEF-TFGridNet~\citep{usef}, SoloSpeech~\citep{solospeech}, MeanFlow-TSE~\citep{meanflowtse}, and LauraTSE~\citep{lauratse}; the SS-specific systems are SepFormer~\citep{sepformer}, TF-GridNet~\citep{tfgridnet}, and MossFormer2~\citep{mossformer2}; and the unified systems are UniSE~\citep{unise} and LLaSE-G1~\citep{llaseg1}. USEF-TFGridNet, SepFormer, and TF-GridNet are retrained with our data pipeline; the remaining systems are evaluated with their official checkpoints. Training and inference details are given in Appendix~\ref{app:baselines}.

\textbf{Metrics.}
We evaluate perceptual quality with DNSMOS~\citep{dnsmosp808} and UTMOS~\citep{utmos}; speaker fidelity with speaker similarity to the clean reference (SpkSim), computed using a WavLM-Large-based ECAPA-TDNN~\citep{ecapatdnn}; and linguistic integrity, i.e., the preservation of phonetic and lexical content, with Levenshtein phoneme similarity (LPS)~\citep{lps}, SpeechBERTScore (SBS)~\citep{sbs}, and differential word error rate (dWER).
We define dWER as the WER between the transcriptions of the system output and the clean reference, both obtained using \texttt{cohere-transcribe-03-2026}~\citep{cohere}, since the original LibriSpeech transcripts do not match the references truncated under the \texttt{min} setting of LibriMix.
As interference leakage, target omission, and speaker swapping can all corrupt the output transcription, we use dWER as the primary indicator of attribution errors.
This evidence is imperfect, as dWER is also affected by reconstruction artifacts and may miss speaker-identity errors that preserve the transcript.
We therefore interpret dWER together with LPS, SBS, and SpkSim, and analyze the contribution of reconstruction in Appendix~\ref{app:ceiling}.

\textbf{Implementation.}
% The separator is initialized from the official WavLM-Large checkpoint, with all parameters updated during training, and each mini-batch is assigned to SS or TSE with equal probability.
The separator is initialized from the official WavLM-Large checkpoint and fully fine-tuned, with each mini-batch assigned to SS or TSE with equal probability.
The reconstruction module follows StuPASE~\citep{stupase}, with a 16-layer DiT~\citep{dit,f5tts} as the CFM backbone and a 12-layer Vocos~\citep{vocos} as the Mel vocoder. All hyperparameters are listed in Appendix~\ref{app:impl}, and the computational cost of input composition, which grows with the number of composed streams, is analyzed in Appendix~\ref{app:cost}.

\subsection{Comparison with Prior Systems}
\label{sec:comparison}

\begin{table}[t]
\centering
\caption{Comparison with baseline systems on Libri2Mix, Libri3Mix, and Libri4Mix.
Best result per column within each mode is \textbf{bold}.
DNS: DNSMOS; UT: UTMOS.}
\label{tab:main}
\setlength{\tabcolsep}{1.4mm}
\renewcommand{\arraystretch}{1.05}
\resizebox{\linewidth}{!}{
\begin{tabular}{@{}llcccccc@{\hskip 4mm}cccccc@{}}
\toprule

% ==================== Table header ====================
\multirow{2}{*}{Method} & \multirow{2}{*}{Mode}
& \multicolumn{6}{c}{Mix-Clean}
& \multicolumn{6}{c}{Mix-Both} \\
\cmidrule(lr){3-8} \cmidrule(l){9-14}
& & DNS$\uparrow$ & UT$\uparrow$ & SpkSim$\uparrow$ & LPS$\uparrow$ & SBS$\uparrow$ & dWER(\%)$\downarrow$
& DNS$\uparrow$ & UT$\uparrow$ & SpkSim$\uparrow$ & LPS$\uparrow$ & SBS$\uparrow$ & dWER(\%)$\downarrow$ \\
\midrule

% ==================== Libri2Mix ====================
\multicolumn{14}{c}{\textbf{Libri2Mix}} \\
% \cmidrule(lr){1-14}
\midrule
% \multicolumn{14}{@{}l}{\textit{TSE-specific}} \\
% \cmidrule(lr){1-14}

USEF-TFGridNet & \multirow{4}{*}{TSE}
& 3.74 & 3.79 & 0.92 & 0.95 & 0.90 & 3.03
& 3.61 & 3.32 & 0.79 & 0.88 & 0.80 & 6.04 \\
SoloSpeech
& & 3.84 & 3.81 & 0.90 & 0.91 & 0.87 & 5.49
& 3.72 & 3.42 & 0.79 & 0.85 & 0.78 & 11.66 \\
MeanFlow-TSE
& & 3.69 & 3.89 & \textbf{0.94} & 0.96 & \textbf{0.92} & 1.78
& 3.55 & 3.63 & \textbf{0.81} & 0.90 & 0.82 & 5.47 \\
LauraTSE
& & 3.84 & \textbf{4.14} & 0.82 & 0.93 & 0.89 & 3.37
& $-$ & $-$ & $-$ & $-$ & $-$ & $-$ \\

\midrule
% \multicolumn{14}{@{}l}{\textit{SS-specific}} \\
% \cmidrule(lr){1-14}

SepFormer & \multirow{3}{*}{SS}
& 3.41 & 3.16 & 0.88 & 0.95 & 0.85 & 1.67
& 3.05 & 2.31 & 0.68 & 0.80 & 0.72 & 8.13 \\
TF-GridNet
& & 3.68 & 3.61 & \textbf{0.93} & \textbf{0.97} & 0.89 & 1.10
& 3.52 & 2.97 & \textbf{0.80} & 0.88 & 0.77 & 4.99 \\
MossFormer2
& & 3.73 & 3.95 & 0.91 & 0.93 & 0.88 & 5.58
& 3.56 & 3.66 & 0.76 & 0.86 & 0.79 & 8.94 \\

\midrule
% \multicolumn{14}{@{}l}{\textit{Unified}} \\
% \cmidrule(lr){1-14}

\multirow{2}{*}{UniSE} & TSE
& 3.77 & \textbf{4.14} & 0.63 & 0.82 & 0.83 & 16.46
& 3.76 & \textbf{4.08} & 0.52 & 0.62 & 0.72 & 43.96 \\
& SS
& 3.77 & \textbf{4.13} & 0.60 & 0.83 & 0.83 & 15.48
& 3.75 & 4.03 & 0.45 & 0.62 & 0.71 & 44.86 \\

\multirow{2}{*}{LLaSE-G1} & TSE
& 3.51 & 2.73 & 0.35 & 0.65 & 0.70 & 27.95
& 3.43 & 2.48 & 0.25 & 0.45 & 0.60 & 58.39 \\
& SS
& 3.49 & 2.38 & 0.28 & 0.55 & 0.65 & 39.79
& 3.41 & 2.14 & 0.19 & 0.36 & 0.56 & 68.61 \\

\midrule

\multirow{2}{*}{\textbf{CoReSep}} & TSE
& \textbf{3.89} & 3.93 & 0.86 & \textbf{0.97} & \textbf{0.92} & \textbf{1.22}
& \textbf{3.96} & \textbf{4.08} & 0.77 & \textbf{0.94} & \textbf{0.88} & \textbf{3.93} \\
& SS
& \textbf{3.89} & 3.94 & 0.86 & \textbf{0.97} & \textbf{0.92} & \textbf{0.85}
& \textbf{3.96} & \textbf{4.08} & 0.76 & \textbf{0.95} & \textbf{0.88} & \textbf{3.65} \\

% ==================== Libri3Mix ====================
\midrule
\multicolumn{14}{c}{\textbf{Libri3Mix}} \\
% \cmidrule(lr){1-14}
\midrule

USEF-TFGridNet & \multirow{1}{*}{TSE}
& 3.37 & 2.78 & \textbf{0.77} & 0.78 & 0.74 & 12.62
& 3.23 & 2.37 & 0.64 & 0.62 & 0.65 & 24.28 \\
\midrule

TF-GridNet & \multirow{1}{*}{SS}
& 3.32 & 2.68 & \textbf{0.80} & 0.85 & 0.76 & 6.55
& 3.18 & 2.20 & \textbf{0.68} & 0.69 & 0.66 & 17.65 \\
% \multicolumn{14}{@{}l}{\textit{TSE-specific}} \\
% \cmidrule(lr){1-14}
\midrule

\multirow{2}{*}{\textbf{CoReSep}} & TSE
& \textbf{3.86} & \textbf{3.95} & 0.75 & \textbf{0.93} & \textbf{0.88} & \textbf{5.50}
& \textbf{3.88} & \textbf{4.00} & \textbf{0.67} & \textbf{0.88} & \textbf{0.84} & \textbf{11.83} \\
& SS
& \textbf{3.86} & \textbf{3.95} & 0.75 & \textbf{0.94} & \textbf{0.88} & \textbf{4.07}
& \textbf{3.88} & \textbf{4.00} & 0.65 & \textbf{0.89} & \textbf{0.84} & \textbf{10.76} \\

% ==================== Libri4Mix ====================
\midrule
\multicolumn{14}{c}{\textbf{Libri4Mix}} \\
% \cmidrule(lr){1-14}
\midrule

USEF-TFGridNet & \multirow{1}{*}{TSE}
& 3.18 & 2.24 & 0.64 & 0.59 & 0.64 & 26.52
& 3.10 & 1.99 & 0.55 & 0.46 & 0.58 & 40.53 \\
\midrule

TF-GridNet & \multirow{1}{*}{SS}
& 2.99 & 1.83 & \textbf{0.65} & 0.56 & 0.60 & 27.56
& 2.92 & 1.62 & \textbf{0.54} & 0.42 & 0.54 & 43.19 \\
% \multicolumn{14}{@{}l}{\textit{TSE-specific}} \\
% \cmidrule(lr){1-14}
\midrule

\multirow{2}{*}{\textbf{CoReSep}} & TSE
& \textbf{3.84} & \textbf{3.90} & \textbf{0.66} & \textbf{0.85} & \textbf{0.83} & \textbf{14.93}
& \textbf{3.84} & \textbf{3.90} & \textbf{0.59} & \textbf{0.78} & \textbf{0.79} & \textbf{24.68} \\
& SS
& \textbf{3.83} & \textbf{3.84} & 0.62 & \textbf{0.82} & \textbf{0.82} & \textbf{18.17}
& \textbf{3.84} & \textbf{3.83} & \textbf{0.54} & \textbf{0.74} & \textbf{0.76} & \textbf{29.28} \\

\bottomrule
\end{tabular}}
\end{table}

\begin{table}[t]
\centering
\caption{Results on the reverberant EchoSet test set. All systems are evaluated in the SS mode.}
% \small
\footnotesize
\label{tab:echoset}
\setlength{\tabcolsep}{4pt}
\begin{tabular}{@{}lcccccc@{}}
\toprule
Method & DNSMOS$\uparrow$ & UTMOS$\uparrow$ & SpkSim$\uparrow$ & LPS$\uparrow$ & SBS$\uparrow$ & dWER(\%)$\downarrow$ \\
\midrule
TF-GridNet & 3.30 & 1.81 & 0.75 & 0.86 & 0.73 & 7.73 \\
CoReSep & \textbf{3.76} & \textbf{3.90} & \textbf{0.81} & \textbf{0.93} & \textbf{0.89} & \textbf{5.74} \\
\bottomrule
\end{tabular}
\end{table}

% Table~\ref{tab:main} summarizes the comparison results on Libri2Mix, Libri3Mix, and Libri4Mix. For Libri2Mix, CoReSep is trained on two-speaker mixtures, whereas for Libri3Mix and Libri4Mix, it is trained on mixtures of two to four speakers. In all cases, the number of speakers is assumed known at inference, so SS instantiates $K=N$ output streams. Models are grouped by their supported tasks and evaluated under all applicable settings. We first focus on Libri2Mix to establish an overall comparison with the baseline systems and make the following key observations.
Table~\ref{tab:main} summarizes the results on Libri2Mix, Libri3Mix, and Libri4Mix. For Libri2Mix, CoReSep is trained on two-speaker mixtures, whereas for Libri3Mix and Libri4Mix, it is trained on mixtures of two to four speakers. In all cases, the number of speakers is assumed known at inference, so SS instantiates $K=N$ output streams.
% Models are grouped by their supported tasks and evaluated under all applicable settings.
Models are grouped by supported tasks; we first focus on Libri2Mix to establish an overall comparison with the baselines.

\textbf{TSE:}
% CoReSep achieves the lowest dWER in both conditions, yielding a 28\%--31\% relative reduction over the strongest TSE-specific baseline, MeanFlow-TSE, while matching or surpassing all baselines on LPS and SBS. It also attains the highest DNSMOS across both conditions and remains competitive on UTMOS. 
CoReSep achieves the lowest dWER in both conditions, reducing it by 28\%--31\% relative to the strongest TSE-specific baseline, MeanFlow-TSE (1.22\% vs.\ 1.78\% on Mix-Clean and 3.93\% vs.\ 5.47\% on Mix-Both), while matching or surpassing all baselines on LPS and SBS. It also attains the highest DNSMOS in both conditions and remains competitive on UTMOS.

\textbf{SS:}
% CoReSep likewise achieves the lowest dWER across conditions, outperforming the strongest SS baseline, TF-GridNet, by 23\%--27\% relative. This advantage is particularly pronounced under noise, where competing acoustic models suffer steeper drops in linguistic integrity (e.g., TF-GridNet loses 0.09 LPS and 0.12 SBS from clean to noisy mixtures, compared with 0.02 and 0.04 for CoReSep).
CoReSep likewise achieves the lowest dWER in both conditions, reducing it by 23\%--27\% relative to the strongest SS baseline, TF-GridNet (0.85\% vs.\ 1.10\% and 3.65\% vs.\ 4.99\%). This advantage is particularly pronounced under noise, where acoustic baselines suffer steeper drops in linguistic integrity; for instance, the SBS of TF-GridNet drops from 0.89 to 0.77, whereas that of CoReSep drops only from 0.92 to 0.88.

% \textbf{Speaker similarity:}
% In both tasks, CoReSep trails the strongest acoustic baselines in SpkSim (e.g., 0.86 vs.\ 0.94 for MeanFlow-TSE and 0.93 for TF-GridNet on Mix-Clean). As analyzed in Appendix~\ref{app:ceiling}, this gap is mainly bounded by the reconstruction back-end.
In both tasks, CoReSep trails the strongest acoustic baselines in SpkSim (e.g., 0.86 vs.\ 0.94 for MeanFlow-TSE and 0.93 for TF-GridNet on Mix-Clean). As analyzed in Appendix~\ref{app:ceiling}, this gap is mainly attributable to the SpkSim ceiling of the reconstruction back-end.

% \textbf{Unified systems:}
% CoReSep shows an even larger advantage over the general-purpose unified systems UniSE and LLaSE-G1, reducing dWER by approximately an order of magnitude.
% Notably, LLaSE-G1 degrades substantially from TSE to SS, whereas CoReSep maintains comparable perceptual quality and speaker fidelity across the two tasks. The results also highlight that perceptual quality alone does not reliably reflect source attribution: for instance, UniSE achieves the highest UTMOS on mix-clean despite substantially higher dWER.
\textbf{Unified systems:}
CoReSep shows an even larger advantage over the general-purpose unified systems UniSE and LLaSE-G1, reducing dWER by more than an order of magnitude.
Notably, LLaSE-G1 degrades substantially from TSE to SS, whereas CoReSep maintains comparable perceptual quality and speaker fidelity across the two tasks. The results also highlight that perceptual quality alone does not reliably reflect source attribution: for instance, UniSE achieves the highest UTMOS on Mix-Clean despite substantially higher dWER.

% Overall, CoReSep demonstrates consistently stronger linguistic integrity and source attribution across both TSE and SS, while maintaining competitive perceptual quality and speaker fidelity. Its advantage is particularly evident under noisy conditions, suggesting greater robustness to degraded acoustic evidence. Moreover, its consistent performance across the two tasks shows that unified modeling does not come at the expense of task-specific effectiveness.
Overall, CoReSep achieves consistently stronger linguistic integrity and source attribution on both TSE and SS while maintaining competitive perceptual quality. Its advantage is particularly evident under noise, suggesting greater robustness to degraded acoustic evidence. Moreover, as a single model surpasses task-specific systems in linguistic integrity on both tasks, unified modeling does not come at the expense of task-specific effectiveness.

% We next examine Libri3Mix and Libri4Mix to assess the scalability of CoReSep to larger speaker counts. Since most baseline systems do not directly support these settings, we retrain TF-GridNet on the corresponding three- and four-speaker datasets for comparison. As the number of speakers increases, performance degrades to some extent for all models. Nevertheless, CoReSep consistently outperforms TF-GridNet in perceptual quality and linguistic fidelity, with the performance gap becoming more pronounced at larger speaker counts.
We next evaluate scalability to larger speaker counts on Libri3Mix and Libri4Mix.
Since most baselines lack suitable checkpoints, we retrain USEF-TFGridNet and TF-GridNet separately for 3 and 4 speakers, whereas a single CoReSep model handles both. While all models degrade with more speakers, CoReSep consistently outperforms both baselines in perceptual quality and linguistic integrity, widening its advantage on LPS, SBS, and UTMOS.

% Finally, we compare CoReSep with TF-GridNet, a strong discriminative SS model, on EchoSet. Since EchoSet provides no enrollment utterances, only SS is evaluated. For this comparison, both systems are retrained on reverberant mixtures rather than reusing the models above (see Appendix~\ref{app:data} for the training data).
% As shown in Table~\ref{tab:echoset}, CoReSep outperforms TF-GridNet on all metrics, reducing dWER from 7.73\% to 5.74\% (26\% relative) and improving LPS (0.93 vs.\ 0.86) and SBS (0.89 vs.\ 0.73). Unlike on LibriMix, where TF-GridNet achieves higher or equal SpkSim, CoReSep also attains higher speaker similarity on EchoSet (0.81 vs.\ 0.75), while the largest margin appears in UTMOS (3.90 vs.\ 1.81). These results indicate that the advantages of CoReSep carry over to more realistic acoustic conditions.
Finally, we evaluate SS on EchoSet (which lacks enrollment), with both CoReSep and TF-GridNet retrained on reverberant mixtures (Appendix~\ref{app:data}).
As shown in Table~\ref{tab:echoset}, CoReSep outperforms TF-GridNet across all metrics, lowering dWER from 7.73\% to 5.74\% (26\% relative) and improving LPS (0.93 vs.\ 0.86) and SBS (0.89 vs.\ 0.73), while UTMOS more than doubles (3.90 vs.\ 1.81). Notably, CoReSep also achieves higher SpkSim (0.81 vs.\ 0.75), reversing TF-GridNet's advantage on LibriMix. This confirms that CoReSep's advantages carry over to realistic acoustic conditions.

\begin{table}[t]
\centering
% \caption{Ablation results on Libri2Mix evaluating unified modeling and pretrained SFM priors. FS denotes training from scratch with random initialization.}
\caption{Ablation on unified modeling and the pretrained SFM prior on Libri2Mix. FS: trained from scratch. All outputs are decoded by the layer-24 WavLM vocoder without the CFM back-end.}
\label{tab:training}
\footnotesize
\begin{tabular}{@{}llccccccc@{}}
\toprule
\multirow{2}{*}{Model} & \multirow{2}{*}{Mode}
& \multicolumn{3}{c}{Mix-Clean} & & \multicolumn{3}{c}{Mix-Both} \\
\cmidrule(lr){3-5} \cmidrule(l){7-9}
& & LPS & SBS & dWER (\%) & & LPS & SBS & dWER (\%) \\
\midrule
Separator-TSEonly & TSE & 0.96 & 0.91 & 1.36 & & 0.94 & 0.88 & 4.06 \\
Separator-SSonly  & SS  & 0.96 & 0.91 & 1.45 & & 0.94 & 0.87 & 4.79 \\
\midrule
\multirow{2}{*}{Separator}
& TSE & 0.96 & 0.91 & 1.51 & & 0.94 & 0.88 & 3.92 \\
& SS  & 0.96 & 0.91 & 1.29 & & 0.95 & 0.87 & 3.58 \\
\midrule
% \multicolumn{9}{@{}l}{\textit{Initialization}} \\
\multirow{2}{*}{Separator-FS}
& TSE & 0.92 & 0.87 & 5.99 & & 0.83 & 0.80 & 16.73 \\
& SS  & 0.93 & 0.87 & 4.93 & & 0.83 & 0.80 & 16.23 \\
% \multicolumn{9}{@{}l}{\textit{Training regime}} \\
\bottomrule
\end{tabular}
\end{table}

% \begin{table}[t]
% \centering
% \caption{Ablation dWER (\%) results on the Mix-both subsets of Libri2Mix, Libri3Mix, and Libri4Mix for evaluating the effectiveness of input composition.}
% \label{tab:composition}
% \footnotesize
% \begin{tabular}{@{}lccccccc@{}}
% \toprule
% \multirow{2}{*}{Architecture} & \multirow{2}{*}{Multi-Stream Implementation}
% & \multicolumn{2}{c}{Libri2Mix}
% & \multicolumn{2}{c}{Libri3Mix}
% & \multicolumn{2}{c}{Libri4Mix} \\
% \cmidrule(lr){3-4} \cmidrule(lr){5-6} \cmidrule(l){7-8}
% & & TSE & SS
% & TSE & SS
% & TSE & SS \\
% \midrule
% \multirow{2}{*}{WavLM}
% & Input Composition
% & \textbf{5.55} & \textbf{3.56}
% & \textbf{11.63} & \textbf{10.52}
% & \textbf{23.53} & \textbf{28.27} \\

% & Zero-Padded Composition
% & 5.68 & 6.21
% & 16.49 & 18.93
% & 35.93 & 42.95 \\
% \midrule
% WavLM+Heads
% & SUPERB-style
% & $-$ & 5.87
% & $-$ & 21.47
% & $-$ & 39.81 \\
% \bottomrule
% \end{tabular}
% \end{table}

\subsection{Ablation Study}
\label{sec:ablation}
% We first examine whether unified modeling compromises the performance of either SS or TSE. We then validate two key design choices: (i) the effectiveness of the pretrained SFM prior and (ii) the benefit of input composition. To isolate the separator itself, all ablations exclude the CFM back-end. Metrics are computed by decoding the separator outputs with a dedicated vocoder trained on layer-24 WavLM representations (L24 vocoder).
We first examine whether unified modeling compromises the performance of either SS or TSE, and then validate two key design choices: (i) the pretrained SFM prior and (ii) input composition. To isolate the separator itself, all ablations exclude the CFM back-end, and metrics are computed by decoding the separator outputs with a dedicated vocoder trained on layer-24 WavLM representations.

\paragraph{Unified modeling.}
% Table~\ref{tab:training} compares the unified Separator with task-specific variants trained only on TSE or SS. Across both tasks and conditions, the unified model achieves comparable LPS, SBS, and dWER to the corresponding single-task models, and even performs slightly better in several settings. These results indicate that jointly modeling SS and TSE within a single separator does not compromise task-specific performance.
Table~\ref{tab:training} compares the unified Separator with task-specific variants trained only on TSE or SS.
% Across both tasks and conditions, the unified model achieves LPS and SBS comparable to the corresponding single-task models, and lower dWER in three of the four settings. These results indicate that jointly modeling SS and TSE within a single separator does not compromise task-specific performance.
Across tasks and conditions, the unified model achieves comparable LPS and SBS while obtaining lower dWER in three of the four settings, demonstrating that joint modeling does not compromise task-specific performance.

\paragraph{Pretrained SFM prior.}
We compare two variants with the same WavLM-Large architecture: the default Separator, initialized from the pretrained checkpoint to inherit its phonological prior, and Separator-FS, trained from scratch with random initialization.
Apart from the learning rate and training length, which are adjusted for training from scratch (Appendix~\ref{app:impl}), all other settings are identical.
As shown in Table~\ref{tab:training}, removing the pretrained initialization increases dWER roughly fourfold in both conditions, and the degradation is more severe under noise, where dWER exceeds 16\% and LPS drops from 0.94--0.95 to 0.83.
% These results demonstrate the benefit of the pretrained prior, particularly under challenging acoustic conditions.
These results demonstrate the overall benefit of pretraining, particularly under challenging acoustic conditions.

% PASE~\citep{PASE} interprets this prior primarily as a high-level constraint on linguistic content, where intact context guides the recovery of corrupted speech.
In speech enhancement, PASE~\citep{PASE} attributes this benefit primarily to the phonological prior, a high-level constraint on linguistic content, where intact context guides the recovery of corrupted speech.
For SS and TSE, however, source attribution also requires acoustic information to distinguish speakers.
Prior layer-wise analyses of WavLM~\citep{WavLM,Comparative_layerwise_SSL_analysis} report that lower and intermediate layers retain more acoustic and speaker-related information, whereas higher layers encode increasingly phonetic and contextual information.
We therefore hypothesize that, for SS and TSE, the pretrained SFM contributes more than the phonological prior emphasized by PASE: its acoustic and speaker-related cues support speaker discrimination and enrollment matching, while its phonetic and contextual information helps maintain a coherent linguistic trajectory within each output stream.

\begin{table}[t]
\centering
\caption{Ablation on input composition: dWER (\%) on the Mix-Both subsets of Libri2Mix, Libri3Mix, and Libri4Mix. All three composition variants are trained once on two- to four-speaker mixtures, whereas the output-head baselines are trained separately for each speaker count. Decoding follows Table~\ref{tab:training}.}
\label{tab:composition}
\footnotesize
\begin{tabular}{@{}lccccccc@{}}
\toprule
\multirow{2}{*}{Architecture} & \multirow{2}{*}{Multi-Stream Implementation}
& \multicolumn{2}{c}{Libri2Mix}
& \multicolumn{2}{c}{Libri3Mix}
& \multicolumn{2}{c}{Libri4Mix} \\
\cmidrule(lr){3-4} \cmidrule(lr){5-6} \cmidrule(l){7-8}
& & TSE & SS
& TSE & SS
& TSE & SS \\
\midrule
\multirow{3}{*}{WavLM}
& Input Composition
& 5.55 & \textbf{3.56}
& \textbf{11.63} & \textbf{10.52}
& \textbf{23.53} & \textbf{28.27} \\

& Zero-Padded Composition
& 5.68 & 6.21
& 16.49 & 18.93
& 35.93 & 42.95 \\

& Stream-Isolated Composition
& \textbf{4.39} & 4.38
& 11.69 & 13.81
& 24.94 & 51.78 \\
\midrule
\multirow{2}{*}{WavLM+Heads}
& Lightweight LSTM Heads
& $-$ & 5.87
& $-$ & 21.47
& $-$ & 39.81 \\

& Large BSRNN Heads
& $-$ & 4.83
& $-$ & 18.57
& $-$ & 36.99 \\
\bottomrule
\end{tabular}
\end{table}

\paragraph{Input composition.}
% We compare input composition with three alternative multi-stream implementations: zero-padded composition, which retains the composed sequence length but replaces the additional mixture copies with zeros; stream-isolated composition, which retains all mixture copies but applies a block-diagonal attention mask so that each copy attends only to itself; and a SUPERB-style baseline~\citep{superbsg}, which keeps a single-stream mixture input and reads out the speaker streams through multiple output heads. The first removes the per-stream mixture copies while keeping attention across segments, whereas the second keeps the copies while removing cross-stream interaction. As its number of heads is fixed, the SUPERB-style baseline is trained separately for each speaker count, whereas all three composition variants are trained once on two- to four-speaker mixtures (details in Appendix~\ref{app:impl}).
We compare input composition with four alternative multi-stream implementations: zero-padded composition, which retains the composed sequence length but replaces the additional mixture copies with zeros; stream-isolated composition, which retains all mixture copies but applies a block-diagonal attention mask so that each copy attends only to itself (the enrollment segment in TSE remains fully attended); a SUPERB-style baseline with lightweight LSTM heads~\citep{superbsg}, which keeps a single-stream mixture input and reads out the speaker streams through multiple output heads; and a variant with large BSRNN heads, which replaces the LSTM heads with dual-path heads~\citep{bsrnn} so that its computation matches that of input composition for each speaker count on 4-s inputs.
Zero-padded composition thus removes the per-stream mixture copies while keeping attention across segments, whereas stream-isolated composition keeps the copies while removing cross-stream interaction.
As their number of heads is fixed, the two output-head baselines are trained separately for each speaker count, whereas all three composition variants are trained once on two- to four-speaker mixtures (details in Appendix~\ref{app:impl}).

% As shown in Table~\ref{tab:composition}, input composition consistently achieves the best SS performance, with its absolute advantage growing on Libri3Mix and Libri4Mix. Zero-padded composition is close on Libri2Mix TSE but already lags on SS, and the gap widens with more speakers. A likely reason is that only the first segment contains the mixture, so later streams must retrieve source information over increasingly long distances. The SUPERB-style baseline also degrades markedly with more speakers despite per-count training, possibly because the shared encoder produces a mixture representation that is not fully disentangled, leaving separation largely to lightweight output heads with limited capacity and no explicit cross-stream interaction. Input composition avoids both issues by giving each stream its own copy of the mixture, allowing all streams to interact within the shared Transformer and leveraging its full modeling capacity for separation.
As shown in Table~\ref{tab:composition}, input composition consistently achieves the best SS performance, with its absolute advantage growing on Libri3Mix and Libri4Mix. Zero-padded composition is close on Libri2Mix TSE but already lags on SS, and the gap widens with more speakers. A likely reason is that only the first segment contains the mixture, so later streams must retrieve source information over increasingly long distances. The output-head baselines also degrade markedly with more speakers despite per-count training. In these baselines, WavLM serves as a feature extractor while separation is delegated to the heads, requiring the shared representation to encode all $K$ speakers. However, WavLM is pretrained to encode only the primary speaker in a mixture~\citep{WavLM}, so this requirement deviates increasingly from pretraining as $K$ grows and is difficult to compensate for through fine-tuning.
Consistent with this, matching the computation with large BSRNN heads improves dWER only slightly (e.g., from 39.81\% to 36.99\% on Libri4Mix), suggesting that the bottleneck lies in the shared representation rather than in head capacity.
Input composition avoids both issues by giving each stream its own copy of the mixture, so that each segment represents a single speaker as in pretraining.

Stream-isolated composition further disentangles the two ingredients of input composition: per-stream mixture copies and cross-stream interaction.
Despite lacking cross-stream attention, it outperforms zero-padded composition on Libri2Mix and Libri3Mix SS (4.38\% vs.\ 6.21\% and 13.81\% vs.\ 18.93\%), confirming the benefit of per-stream copies.
It nevertheless trails input composition by 0.82 and 3.29 percentage points, respectively, a gap attributable to cross-stream interaction, as the attention mask is the only difference between the two.
On Libri4Mix, it collapses to 51.78\%, worse than zero-padded composition and both output-head baselines.
Without cross-stream attention, the copies are distinguishable only through the convolutional position embedding at the two sequence boundaries, so the two interior copies of a four-stream input are processed identically and produce identical outputs.
Cross-stream attention thus allows the streams to coordinate their speaker assignment and becomes indispensable as the number of streams grows.

On TSE, whose input contains a single stream and is thus identical across the composition variants, differences arise only through joint training.
Zero-padded composition is consistently worse than input composition, likely because its weaker SS formulation degrades the jointly trained separator, whereas stream-isolated composition shows no consistent trend: better on Libri2Mix (4.39\% vs.\ 5.55\%), on par on Libri3Mix, and worse on Libri4Mix.

\section{Conclusion}
We presented CoReSep, which unifies SS and TSE by using a pretrained SFM itself as the separator, so that its pretrained prior, notably the phonological prior, helps constrain source attribution. Input composition specifies each task without architectural modification: replicating the mixture representation enables joint decoding of all SS streams, and prefixing an enrollment representation anchors the TSE output to the target speaker. A CFM-based reconstruction module then restores acoustic detail.
CoReSep achieves the lowest dWER among all compared systems in both tasks on LibriMix and outperforms TF-GridNet on all SS metrics on the noisy, reverberant EchoSet. Ablations confirm that unified training compromises neither task, that pretrained initialization substantially improves linguistic integrity, indicating fewer source attribution errors, especially under noise, and that input composition consistently outperforms alternative multi-stream implementations for SS, with larger absolute gains for more speakers. Remaining limitations are that errors and computational cost grow with the number of speakers, and that speaker similarity on LibriMix, limited mainly by the reconstruction module, trails the strongest acoustically driven systems.

\subsection*{AI use statement}

We did not use generative AI tools for any of the tasks with required
disclosure. AI tools were used only sparingly for minor language refinement
and editorial improvements, and all such edits were reviewed by the authors.
We take full responsibility for the final content of this work.

% \subsection*{Ethics statement}

% All experiments in this work are conducted entirely in simulation. The
% research does not involve human subjects, animals, or personal data, and we
% are not aware of any direct ethical concerns, including privacy, security,
% fairness, or conflicts of interest, arising from this work. All datasets and simulators used are publicly available and used in accordance with their licenses.

\subsection*{Reproducibility statement}

All datasets and the pretrained SFM (WavLM) used in this work are publicly available.
Detailed experimental settings, including hyperparameters and implementation
details, are provided in Section~\ref{sec:setup} and
Appendices~\ref{app:data}, \ref{app:baselines}, and \ref{app:impl}.

\subsection*{Acknowledgments}

This work was supported by the National Natural Science Foundation of China (Grant No. U26B2014) and the Yangtze River Delta Science and Technology Innovation Community Joint Research Project (Grant No. 2024CSJGG1100).

\bibliography{iclr2027_conference}
\bibliographystyle{iclr2027_conference}

% \appendix
% \section{Appendix}
% \label{app:data}
% \label{app:baselines}
% \label{app:impl}
% \label{app:ablation}
% \label{app:count}

% =====================================================================
%  Appendix for CoReSep
%  Place \newcommand{\sys}{CoReSep} in the preamble (or replace \sys).
%  Sections are ordered to follow the order of reference in the main text.
% =====================================================================
\newpage
\appendix
\section{Appendix}
% =====================================================================
\subsection{Data Pipeline}
\label{app:data}

\paragraph{Training mixtures.}
All training mixtures are synthesized on the fly with dynamic mixing~\citep{wavesplit}, using speech from the \texttt{train-clean-100}, \texttt{train-clean-360}, and \texttt{train-other-500} subsets of LibriSpeech~\citep{librispeech} (about 1{,}000~h in total) and noise from WHAM!~\citep{wham}.
For each mixture, one source is designated as the target. It is the speaker to be extracted in TSE, and in both tasks the interferer levels are set relative to it. Its enrollment is a different utterance of the same speaker. The remaining sources are drawn from distinct other speakers, so no two sources in a mixture share a speaker.
No loudness normalization is applied. The target is kept at its native level, and each interferer is scaled, independently of the others, to a signal-to-interference ratio (SIR) drawn from $\mathcal{U}[-5,5]$~dB relative to the target. With more than two speakers, the SIR is thus defined pairwise against the target rather than against the sum of the other interferers.
With probability $0.5$, a noise clip is then added at a signal-to-noise ratio (SNR) drawn from $\mathcal{U}[-5,10]$~dB relative to the speech mixture. The noise is excluded from every reference, so all output streams are trained to suppress it.
Finally, the mixture and all sources are rescaled by a common factor such that the largest absolute sample among them equals a peak drawn from $\mathcal{U}[0.5,0.9]$. Since the factor is shared, all SIR and SNR relations are preserved, and each scaled source remains exactly its component in the mixture, serving directly as the clean reference. Since the peak is taken jointly, no signal clips.
The enrollment is rescaled independently to a peak drawn from the same range, so its level carries no information about the level of the target in the mixture.

\paragraph{Reverberant training mixtures.}
The TF-GridNet and CoReSep models evaluated on EchoSet (Table~\ref{tab:echoset}) are trained separately on reverberant mixtures, using room impulse responses (RIRs) from OpenSLR~26 and OpenSLR~28~\citep{ko2017rir}. These mixtures follow the pipeline above with one additional step before level scaling: with probability $0.5$, every source in the mixture is convolved with a different RIR drawn from the same room, so that the sources share a room but differ in their acoustic paths. SIR scaling, noise addition (again with probability $0.5$), and peak rescaling are then applied as described above, with the SIR computed on the reverberant source images. The references are the dry source signals, scaled by the same gains as their reverberant images, so both models are trained to jointly separate and dereverberate; for CoReSep, the teacher representations are likewise computed from the dry sources. When reverberation is applied, the enrollment is convolved with the same RIR as the target.

\paragraph{Segment lengths.}
The mixture length is drawn from $\mathcal{U}[4,8]$~s once per batch and shared by all items in the batch. The composed sequences in a batch therefore have equal length and require no batch-level padding or attention masks.
Utterances longer than this length are randomly cropped. Shorter ones are zero-padded, with the padding split randomly between the two ends.
The enrollment has a fixed length of 3~s, independent of the mixture length, and is cropped or padded in the same way.

\paragraph{Speaker count and stream configuration.}
\sys{} is trained in two configurations. In the two-speaker configuration, every mixture contains $N=2$ speakers; in the multi-speaker configuration, $N$ is drawn uniformly from $\{2,3,4\}$. The task is chosen after the mixtures are generated: each batch is assigned to SS or TSE with equal probability. Both tasks thus share the same speaker-count distribution, and a TSE mixture contains $N-1$ interferers.
For TSE, a single stream is instantiated ($K=1$). For SS, the two-speaker configuration uses $K=N=2$. In the multi-speaker configuration, the speaker count is treated as known with probability $0.75$, in which case $K=N$; otherwise it is treated as unknown, and $K=4$ regardless of $N$. When $K>N$, the reference sources of the $K-N$ surplus streams are all-zero waveforms, whose representations under the frozen WavLM give the silence target $\mathbf{Z}_{\varnothing}$ (Section~\ref{sec:assignment}).
Unless stated otherwise, results on Libri2Mix use the two-speaker configuration, and results on Libri3Mix and Libri4Mix use the multi-speaker configuration.

\paragraph{Evaluation sets.}
Evaluation uses the \texttt{mix-clean} and \texttt{mix-both} test sets of Libri2Mix and Libri3Mix~\citep{librimix} under the \texttt{min} setting. As no official four-speaker version exists, we construct a Libri4Mix test set by extending the official LibriMix generation scripts to four sources. It keeps the same source selection from \texttt{test-clean}, the same loudness normalization and noise addition, and the same \texttt{min}-mode truncation to the shortest source. For all three speaker counts, the \texttt{mix-clean} and \texttt{mix-both} test sets each contain 3{,}000 mixtures.

\paragraph{Train--test separation.}
All training mixtures are synthesized by the pipeline above from the LibriSpeech training subsets, whereas all LibriMix evaluation sets are built from \texttt{test-clean}.
Since LibriSpeech training and test speakers are disjoint, no evaluation speaker is seen during training. Likewise, training and evaluation draw WHAM! noise from its disjoint official training and test splits, respectively.

% =====================================================================
\subsection{Baselines and Inference Protocols}
\label{app:baselines}

\paragraph{Retrained systems.}
Three baselines are retrained from scratch on the mixtures described in Appendix~\ref{app:data}, so that their comparison with \sys{} is not confounded by differences in training data: USEF-TFGridNet~\citep{usef} for TSE, and SepFormer~\citep{sepformer} and TF-GridNet~\citep{tfgridnet} for SS. Apart from the training data, each system follows its official implementation and configuration without modification, using the ESPnet implementation for TF-GridNet, and all are trained to convergence.
% TF-GridNet produces a fixed number of outputs, so it is trained separately for two, three, and four speakers, and the speaker-matched model is used on each test set. SepFormer and USEF-TFGridNet are trained in the two-speaker configuration only; both are therefore evaluated only on Libri2Mix.
TF-GridNet produces a fixed number of outputs, so it is trained separately for two, three, and four speakers, and the speaker-matched model is used on each test set. USEF-TFGridNet is likewise trained separately for each speaker count. SepFormer is trained in the two-speaker configuration only and is therefore evaluated only on Libri2Mix.

\paragraph{Released checkpoints.}
All other systems are evaluated with their officially released checkpoints: SoloSpeech\footnote{\urlstyle{same}\url{https://huggingface.co/OpenSound/SoloSpeech-models}}, MeanFlow-TSE\footnote{\urlstyle{same}\url{https://github.com/rikishimizu/MeanFlow-TSE}}, LauraTSE\footnote{\urlstyle{same}\url{https://github.com/Beilong-Tang/lauraTSE_code}}, MossFormer2\footnote{\urlstyle{same}\url{https://huggingface.co/alibabasglab/MossFormer2_SS_16K}}, UniSE\footnote{\urlstyle{same}\url{https://github.com/alibaba/unified-audio/tree/main/QuarkAudio-UniSE}}, and LLaSE-G1\footnote{\urlstyle{same}\url{https://github.com/Kevin-naticl/LLaSE-G1}}; their training configurations are given in the corresponding publications. Except for MossFormer2, whose training data are not publicly documented, all of them are trained on corpora that include LibriSpeech or LibriMix, so the LibriMix test sets are in-domain for them. Several are trained on substantially more data than the 1{,}000~h used in this work.

\paragraph{Inference protocols.}
For TSE, each speaker in a test mixture serves in turn as the target, so a test set of $N$-speaker mixtures yields $3{,}000N$ extraction trials. For all TSE systems, including \sys{}, the enrollment is a randomly selected utterance of the target speaker other than the one contributing to the mixture, randomly cropped to a fixed length. The selection is governed by a fixed random seed, so all systems receive the same enrollment utterance for a given trial. To avoid a train--test mismatch, the crop length matches the enrollment length each system is trained with, which is 3~s for \sys{}.
For SS, the output streams of every system, including \sys{}, are aligned to the references by permutation-invariant matching. The matching criterion is SI-SDR for systems that estimate waveforms directly. For systems whose outputs are resynthesized by a vocoder or codec decoder, where SI-SDR is not meaningful, matching is performed in the space of each system's training targets, e.g., the final-layer WavLM representations for \sys{}.
All baselines otherwise use the inference settings of their original publications, including the number of sampling steps and the guidance settings of the generative systems. Two cases require comment. The released LauraTSE model does not accept noisy input, so no \texttt{mix-both} results are reported for it. UniSE and LLaSE-G1 recover multiple speakers through cascaded inference passes, each conditioned on the previously extracted speech. We follow their released scripts and, consistent with their original evaluations, report them on Libri2Mix only.

\subsection{Implementation Details}
\label{app:impl}

All modules are trained on four NVIDIA RTX 5880 Ada GPUs with the same learning-rate schedule: a linear warm-up over the first 10\% of training steps, followed by cosine annealing to $1\times10^{-6}$. Batch sizes below are per GPU.

\paragraph{Separator.}
The convolutional encoder and the Transformer encoder are both initialized from the official WavLM-Large checkpoint, and all parameters are updated during training. The targets are produced by a separate, frozen instance of the same checkpoint and are layer-normalized over the joint time and feature axes of each utterance. The separator outputs and the vocoder inputs are normalized in the same way.
The separator is trained for 200k steps with AdamW and a peak learning rate of $5\times10^{-5}$. The batch size is 8 in the two-speaker configuration and 3 in the multi-speaker configuration, shared by SS and TSE batches.
% TODO: weight decay, gradient clipping, numerical precision, and total training time.

\paragraph{Conditional flow matching.}
The CFM backbone is a DiT~\citep{dit} with the modifications of \citet{f5tts}. It has 16 layers, 16 attention heads, a hidden dimension of 1024, and a feed-forward dimension of 2048. The 1024-dimensional separated representation $\hat{\mathbf{Z}}_k$ is linearly projected to 512 dimensions before entering the backbone. Following the masked speech-infilling scheme of \citet{sense} and \citet{stupase}, the masking ratio is drawn from $\mathcal{U}[0.7,1.0]$ for the Mel spectrogram of the target source and from $\mathcal{U}[0.5,1.0]$ for that of the mixture. The module is trained on the outputs of the frozen separator for 100k steps, with a peak learning rate of $2\times10^{-4}$ and a batch size of 16.
At inference, the complete Mel spectrogram is generated with the Euler solver in 8 steps, following \citet{sense}, using classifier-free guidance with a strength of 0.5.
% TODO: which conditions are dropped during training for classifier-free guidance; which separator configuration(s) the CFM is trained on.

\paragraph{Vocoders.}
% Log-Mel spectrograms have 100 bins and are computed with a window and FFT size of 1280 samples and a hop size of 320 samples, i.e., at 50~Hz.
% The Mel vocoder is a 12-layer Vocos~\citep{vocos}, trained on the same data as \citet{stupase}, which does not include LibriSpeech, for 200k steps with a peak learning rate of $2\times10^{-4}$ and a batch size of 60 one-second segments.
% The L24 vocoder, used for representation-level evaluation, is identical except that its input is the layer-24 representation of the frozen WavLM, which has the same 50~Hz frame rate. It is trained on the same data for the same number of steps and never observes the mixture.
Log-Mel spectrograms have 100 bins and are computed with a window and FFT size of 1280 samples and a hop size of 320 samples, i.e., at 50~Hz.
The Mel vocoder is a 12-layer Vocos~\citep{vocos}, trained on the same data as StuPASE~\citep{stupase}, including LibriSpeech with the same data filtering, for 200k steps with a peak learning rate of $2\times10^{-4}$ and a batch size of 60 one-second segments. LibriSpeech is used only from its training subsets, with no test-set utterances included.
The L24 vocoder, used for representation-level evaluation, has the same architecture and optimization settings, except that its input is the layer-24 representation of the frozen WavLM, which has the same 50~Hz frame rate. It is trained on the same data as PASE~\citep{PASE} for 200k steps. All LibriMix evaluation sets, including the extended Libri4Mix, are constructed from test-clean, whose speakers are disjoint from the training subsets. Thus, neither vocoder has been exposed to any evaluation utterance or speaker.

\paragraph{Ablation variants.}
All variants use the same targets and optimization settings as the separator unless stated otherwise.
\begin{itemize}
\item \textbf{Zero-padded composition} keeps one mixture segment and sets the other $K-1$ segments of the encoded sequence to zero, i.e., $\mathbf{X}_{\mathrm{SS}}=[\mathbf{Y};\mathbf{0};\dots;\mathbf{0}]$, so sequence length, parameter count, and compute are unchanged. The TSE composition $[\mathbf{E};\mathbf{Y}]$ is also unchanged, so its TSE results differ from those of the separator only through joint training with the modified SS composition.
\item \textbf{Stream-isolated composition} keeps the SS composition $[\mathbf{Y};\dots;\mathbf{Y}]$ but applies a block-diagonal attention mask in every Transformer layer, during both training and inference, so that each copy attends only to positions within itself. The convolutional position embedding still operates on the composed sequence. Sequence length, parameter count, and the TSE composition $[\mathbf{E};\mathbf{Y}]$ are unchanged.
\item \textbf{Lightweight LSTM heads} (SUPERB-style) encode the mixture once and decode all streams from the shared encoding using a three-layer bidirectional LSTM with 256 hidden units per direction, shared across streams, followed by $K$ parallel linear projections to the $D$-dimensional target space. The encoder is initialized from the same checkpoint and trained jointly with the heads. Besides where the streams are formed, this baseline differs from the separator in being trained on SS alone, with one model per speaker count.
\item \textbf{Large BSRNN heads} replace the shared LSTM with a dual-path recurrent network adapted from BSRNN~\citep{bsrnn}. Since the final-layer WavLM features have no frequency axis, a linear layer first maps each frame to 16 virtual sub-bands of 256 dimensions. A stack of residual dual-path blocks, also shared across streams, then alternates bidirectional LSTMs with 512 hidden units per direction across sub-bands and across time, after which $K$ parallel linear projections map the result to the $D$-dimensional target space. The number of blocks is set to 3, 6, and 10 for $K=2$, $3$, and $4$, respectively, so that the total computation matches that of input composition to within 3\% on 4-s inputs. All other settings follow the lightweight LSTM baseline.
\item \textbf{Separator-FS} uses the same architecture and input composition as the separator but random initialization instead of the pretrained WavLM weights. To account for training from scratch, its peak learning rate is raised to $5\times10^{-4}$ and training is extended to 300k steps; the targets are unchanged.
\item \textbf{Separator-TSEonly} and \textbf{Separator-SSonly} are each trained on a single task under the same recipe, with the same number of optimization steps and the same mixture distribution as the jointly trained separator.
% Each therefore receives twice as many updates on its own task.
\end{itemize}

\subsection{Speaker Counting}
\label{app:count}
% Figure: fig_tau_sweep.pdf  |  Script: fig_tau_sweep.py
% =====================================================================

In the main experiments, SS instantiates $K=N$ streams, so the speaker count must be given at inference. TSE needs no count, since its composition $[\mathbf{E};\mathbf{Y}]$ is independent of the number of interferers. Here we remove this requirement for SS. We run the separator trained in the multi-speaker configuration (Appendix~\ref{app:data}) with $K=4$ on every test mixture and estimate $N$ from the decoded streams, relying on the surplus streams being trained towards the silence target $\mathbf{Z}_{\varnothing}$ (Section~\ref{sec:assignment}). All results are on the \texttt{mix-both} sets.

% \begin{table}[t]
%   \centering
%   \footnotesize
%   \caption{SS with unknown speaker count on the \texttt{mix-both} test sets (3{,}000 mixtures each), using the separator trained in the multi-speaker configuration with $K=4$ and $\tau=0.1$. Over- and under-estimation are the percentages of mixtures with $\hat N>N$ and $\hat N<N$; over-estimation is impossible on Libri4Mix. dWER is computed from the separator outputs decoded by the L24 vocoder, with the known-$N$ row using the same model with $K=N$, and is not comparable with Table~\ref{tab:main}.}
%   \label{tab:count}
%   \begin{tabular}{@{}lccc@{}}
%     \toprule
%     & Libri2Mix & Libri3Mix & Libri4Mix \\
%     \midrule
%     Accuracy (\%)          & 98.40 & 96.43 & 99.47 \\
%     Over-estimation (\%)   & 1.60  & 3.50  & ---   \\
%     Under-estimation (\%)  & 0.00  & 0.07  & 0.53  \\
%     \midrule
%     dWER (\%), known $N$ ($K=N$)   & 3.56 & 10.52 & 28.27 \\
%     dWER (\%), unknown $N$ ($K=4$) & 4.69 & 10.65 & 28.27 \\
%     \bottomrule
%   \end{tabular}
% \end{table}

\begin{table}[t]
  \centering
  \footnotesize
  \caption{SS with unknown speaker count on the \texttt{mix-both} test sets (3{,}000 mixtures each), using the separator trained in the multi-speaker configuration with $\tau=0.1$. Over- and under-estimation are the percentages of mixtures with $\hat N>N$ and $\hat N<N$; over-estimation is impossible on Libri4Mix. dWER is computed with the complete back-end (CFM + Mel vocoder). For unknown $N$ ($K=4$), the evaluated outputs are the $\hat N$ streams selected by the threshold; each missing reference counts all of its words as deletions, and each spurious output counts all of its words as insertions. The known-$N$ row uses the same model with $K=N$.}
  \label{tab:count}
  \begin{tabular}{@{}lccc@{}}
    \toprule
    & Libri2Mix & Libri3Mix & Libri4Mix \\
    \midrule
    Accuracy (\%)          & 98.40 & 96.43 & 99.47 \\
    Over-estimation (\%)   & 1.60  & 3.50  & ---   \\
    Under-estimation (\%)  & 0.00  & 0.07  & 0.53  \\
    \midrule
    dWER (\%), known $N$ ($K=N$)   & 3.44 & 10.76 & 29.28 \\
    dWER (\%), unknown $N$ ($K=4$) & 5.18 & 11.61 & 29.55 \\
    \bottomrule
  \end{tabular}
\end{table}

\begin{figure}[t]
  \centering
  \includegraphics[width=0.6\linewidth]{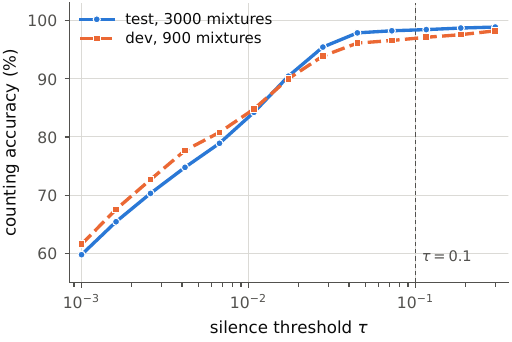}
  \caption{Counting accuracy on the Libri2Mix development and test sets as a function of $\tau$ ($K=4$), evaluated at 13 logarithmically spaced values in $[10^{-3},0.3]$ and at the operating point $\tau=0.1$ (dashed line).}
  \label{fig:tau}
\end{figure}

\paragraph{Estimating the speaker count.}
A stream is declared active if its representation deviates sufficiently from $\mathbf{Z}_{\varnothing}$:
\begin{equation}
  s_j = \frac{1}{TD}\bigl\lVert \hat{\mathbf{Z}}_j - \mathbf{Z}_{\varnothing} \bigr\rVert_F^2 ,
  \qquad
  \hat{N} = \bigl\lvert \{\, j : s_j > \tau \,\} \bigr\rvert ,
  \label{eq:count}
\end{equation}
where $\hat{\mathbf{Z}}_j$ and $\mathbf{Z}_{\varnothing}$ are layer-normalized over the joint $(T,D)$ axes. Under this normalization, $s_j = 2(1-\rho_j)$, where $\rho_j$ is the Pearson correlation between the two representations over all $TD$ entries.
A surplus stream may carry some residual content and still be treated as silent, so $\tau$ need not be tight on that side; it only needs to leave a margin below the statistics of active streams. On the Libri2Mix development set, the smallest statistic of any active stream is $0.34$, and we fix $\tau=0.1$, i.e., a stream is declared silent when $\rho_j\geq 0.95$.
The choice is not critical. Over $\tau\in[0.045,0.3]$, counting accuracy on Libri2Mix stays within $96.1$--$98.2\%$ on the development set and $97.9$--$98.9\%$ on the test set (Figure~\ref{fig:tau}). At test time, the rule uses the decoded streams alone, with neither references nor a counting module.

% \paragraph{Results.}
% Table~\ref{tab:count} reports the results at $\tau=0.1$. Counting accuracy is at least $96.43\%$ at every speaker count. Errors are predominantly over-estimates, i.e., surplus streams declared active; under-estimates occur on only $0.07\%$ of Libri3Mix and $0.53\%$ of Libri4Mix mixtures.
% Since dWER is computed on the $N$ streams matched to the references by PIT, it does not depend on $\tau$. The difference between known and unknown speaker count therefore reflects the change of composition from $K=N$ to $K=4$. This cost shrinks as $N$ approaches $K$: it is $1.13$ points on Libri2Mix, $0.13$ points on Libri3Mix, and zero on Libri4Mix, where the two settings coincide.
% Given an upper bound $K$ on the number of speakers, a single model can therefore separate mixtures of unknown speaker count without a dedicated counting module. Our evaluation covers $2\leq N\leq K=4$; single-speaker inputs are not evaluated and are also absent from training.

\begin{table}[t]
  \centering
  \footnotesize
  \caption{dWER (\%) on the \texttt{mix-both} test sets, broken down by the counting outcome of the unknown-$N$ setting ($K=4$, $\tau=0.1$). Both settings are evaluated on the same mixtures and scored as in Table~\ref{tab:count}.}
  \label{tab:count_breakdown}
  \begin{tabular}{@{}llrcc@{}}
    \toprule
    Test set & Counting outcome & \#Mixtures & Known $N$ & Unknown $N$ \\
    \midrule
    Libri2Mix & Correct          & 2{,}952 & 3.40  & 3.95  \\
              & Over-estimated   & 48      & 5.30  & 56.48 \\
    \midrule
    Libri3Mix & Correct          & 2{,}893 & 10.36 & 10.30 \\
              & Over-estimated   & 105     & 23.45 & 54.67 \\
              & Under-estimated  & 2       & 50.00 & 37.50 \\
    \midrule
    Libri4Mix & Correct          & 2{,}984 & 29.23 & 29.53 \\
              & Under-estimated  & 16      & 41.46 & 33.99 \\
    \bottomrule
  \end{tabular}
\end{table}

\paragraph{Results.}
Table~\ref{tab:count} reports the results at $\tau=0.1$. Counting accuracy is at least $96.43\%$ at every speaker count. Errors are predominantly over-estimates, i.e., surplus streams declared active; under-estimates occur on only $0.07\%$ of Libri3Mix and $0.53\%$ of Libri4Mix mixtures.
To measure the end-to-end effect of counting errors, dWER is evaluated on the $\hat N$ streams selected by the threshold rather than on $N$ streams chosen with the references. All $\hat N$ streams are reconstructed by the complete back-end and aligned to the $N$ references by an optimal assignment in the representation space, which is the only step that uses the references. Each missing reference ($\hat N<N$) contributes all of its words as deletions, and each spurious output ($\hat N>N$) contributes all words of its transcription as insertions; the denominator is the total number of reference words, as in the known-$N$ setting.
The cost of an unknown speaker count is $1.74$, $0.85$, and $0.27$ points on Libri2Mix, Libri3Mix, and Libri4Mix, respectively, and is concentrated in over-estimated mixtures. Table~\ref{tab:count_breakdown} breaks down dWER by the counting outcome. On mixtures whose count is correctly estimated, the two settings are nearly identical, within a variation of about $0.3$ points due to CFM sampling; on Libri2Mix, the remaining gap also includes the effect of composing four instead of two streams. Over-estimated mixtures, by contrast, have dWERs above $50\%$ in the unknown-$N$ setting. In these mixtures, a surplus stream either takes part of a speaker's speech, so that the matched stream also loses words, or carries a weak residual that the generative back-end reconstructs as fluent speech, which then counts entirely as insertions.
Under-estimation is rare and occurs mainly when a speaker says only a few words (a median of 5--6, about half the typical length). For such short utterances, the separated representation carries little content and stays close to $\mathbf{Z}_{\varnothing}$, so its statistic falls below $\tau$ and the speaker is missed. With a known count, the same stream is still reconstructed. Since streams assigned to $\mathbf{Z}_{\varnothing}$ are excluded from CFM training, the CFM has never been conditioned on such near-silent representations and largely falls back to unconditional generation, producing speech content that does not match the reference; the resulting errors can exceed the number of reference words. When the speaker is missed instead, the errors are limited to the reference words, all counted as deletions. This is why unknown $N$ yields a lower dWER than known $N$ on under-estimated mixtures.
Given an upper bound $K$ on the number of speakers, a single model can therefore separate mixtures of unknown speaker count without a dedicated counting module. Our evaluation covers $2\leq N\leq K=4$; single-speaker inputs are not evaluated and are also absent from training.

% \begin{table}[t]
% \centering
% \caption{Parameter count and MACs per module, normalized per second of 16~kHz audio. The separator is measured on the mixture alone, and the CFM for a single DiT forward pass; the cost at inference follows the scaling in the last column. The frozen WavLM that provides the training targets is not used at inference and is excluded.}
% \label{tab:cost}
% \footnotesize
% \begin{tabular}{@{}lrrl@{}}
% \toprule
% Module & Params (M) & GMACs/s & Applied at inference \\
% \midrule
% Separator                   & 315.44 & 18.08 & once; length $KT$ (SS) or $T_e+T$ (TSE) \\
% CFM (DiT), one forward pass & 248.26 &  7.38 & $S$ steps $\times$ 2 (CFG) $\times$ $K$ streams \\
% Mel vocoder                 & 113.73 &  5.69 & once per stream \\
% \midrule
% Total                       & 677.43 & \multicolumn{2}{l}{see text} \\
% \bottomrule
% \end{tabular}
% \end{table}

\begin{table}[t]
\centering
\caption{Parameter count and MACs per module, normalized per second of 16~kHz audio. The separator is measured on the mixture alone, and the CFM for a single DiT forward pass; the cost at inference follows the scaling in the last column. Totals are given for SS with $S=8$ sampling steps. The frozen WavLM that provides the training targets is not used at inference and is excluded.}
\label{tab:cost}
\footnotesize
\begin{tabular}{@{}lrrl@{}}
\toprule
Module & Params (M) & GMACs/s & Applied at inference \\
\midrule
Separator                   & 315.44 & 18.08 & once; length $KT$ (SS) or $T_e+T$ (TSE) \\
CFM (DiT), one forward pass & 248.26 &  7.38 & $S$ steps $\times$ 2 (CFG) $\times$ $K$ streams \\
Mel vocoder                 & 113.73 &  5.69 & once per stream \\
\midrule
Total, SS ($K{=}2$)         & \multirow{2}{*}{677.43} & 285.5 & \\
Total, SS ($K{=}4$)         &                         & 578.2 & \\
\bottomrule
\end{tabular}
\end{table}

\subsection{Computational Cost}
\label{app:cost}

\paragraph{Model size.}
Table~\ref{tab:cost} lists the parameter count and multiply--accumulate (MAC) cost of each module. The separator has exactly the parameter count of the WavLM-Large checkpoint from which it is initialized, 315.44~M. Input composition introduces no parameters, so both tasks are handled at no parameter cost over the pretrained model. The frozen WavLM that produces the training targets is a second instance of the same checkpoint and is not used at inference. The CFM and the Mel vocoder add 248.26~M and 113.73~M parameters, respectively, giving 677.43~M in total at inference.

\paragraph{Separator cost.}
The separator figure in Table~\ref{tab:cost}, 18.08~GMACs per second of audio, corresponds to a single forward pass over the mixture alone. Input composition multiplies the sequence length by $K$ in SS and extends it by the $T_e$ enrollment frames in TSE. At the utterance lengths used here, the quadratic attention term accounts for only a minority of the separator's compute, so the cost grows close to linearly in $K$: relative to a single pass over the mixture, it is approximately $2.1\times$ for $K=2$ and $4.6\times$ for $K=4$.

\paragraph{Reconstruction cost.}
The CFM figure corresponds to one DiT forward pass. Generation takes $S$ sampling steps, each requiring two forward passes under classifier-free guidance. Both the CFM and the vocoder are applied once per stream with shared parameters, so the reconstruction cost is linear in $K$ and independent of the composition. For two-speaker SS with $S=8$, reconstruction therefore requires approximately $(7.38\times 8\times 2+5.69)\times 2\approx 248$~GMACs per second of mixture audio, against approximately $18.08\times 2.1\approx 38$~GMACs per second for the separator, for a total of about 286~GMACs/s.
For TSE, a single stream is reconstructed, halving the reconstruction cost to approximately 124~GMACs/s, while the separator additionally processes the 3-s enrollment. In this configuration, inference cost is thus dominated by reconstruction rather than separation.

\subsection{Reconstruction Ceilings}
\label{app:ceiling}

By construction, the separator determines which source each output contains: the CFM is trained to reconstruct the source paired with its conditioning representation, and no permutation search is involved in the reconstruction stage. This section therefore examines what the reconstruction path adds and where its limits lie. Table~\ref{tab:floor} compares two decoding paths: the L24 vocoder, which decodes layer-24 representations directly without observing the mixture, and the full back-end (CFM + Mel vocoder). The oracle setting replaces the separated representations with teacher representations of the clean references and thus gives the ceiling of each path; the Mel voc.\ row resynthesizes the clean reference Mel spectrograms and bounds the vocoder alone. The L24 and Mel vocoder oracles are identical across conditions, since neither path observes the mixture.

\paragraph{Speaker similarity.}
With oracle representations, the L24 vocoder reaches a SpkSim of only 0.65, indicating that layer-24 representations carry limited timbre information. The full back-end is subject to two successive ceilings: resynthesizing the clean reference Mel spectrograms with the Mel vocoder yields 0.93, and conditioning the CFM on oracle representations and the mixture yields 0.88 on Mix-Clean and 0.82 on Mix-Both, the latter being lower because timbre must then be recovered from a noisy mixture.
On Mix-Clean, CoReSep reaches 0.86, so relative to perfect similarity, the losses due to the vocoder, the CFM, and separation are 0.07, 0.05, and 0.02, respectively. The vocoder ceiling alone equals the SpkSim of TF-GridNet (0.93) and lies just below that of MeanFlow-TSE (0.94); the gap to these baselines is thus bounded by the reconstruction back-end rather than by separation. On Mix-Both, the CFM ceiling (0.82) exceeds all baselines, whereas CoReSep reaches 0.77/0.76 for TSE/SS. Since the oracle differs from CoReSep only in the conditioning representation, this gap reflects imperfections of the separated representations under noise.

\paragraph{Content.}
The full back-end also yields lower dWER than the L24 vocoder on Mix-Clean, with both oracle (0.48\% vs.\ 0.76\%) and separated representations, whereas the two paths give nearly identical dWER on Mix-Both with separated representations. We do not attribute this difference to a single cause. The lower oracle dWER suggests that part of it reflects output quality, for instance, the ASR model being less robust to L24-vocoded speech; the CFM may also partially compensate for imperfect separated representations using the mixture.
% The excess dWER over each path's own oracle is similar for both paths (within 0.25~pp), which is consistent with limited correction by the back-end, but the present experiments cannot fully separate these factors.

\begin{table}[t]
\centering
\caption{Oracle ceilings and results with separated representations for the decoding paths on Libri2Mix. Oracle replaces the separated representations with teacher representations of the clean references; for Mel voc., it resynthesizes the clean reference Mel spectrograms. voc.: vocoder.}
\label{tab:floor}
\footnotesize
\setlength{\tabcolsep}{2.8pt}
\begin{tabular}{@{}lcccccc@{\hskip 4mm}cccccc@{}}
\toprule
& \multicolumn{6}{c}{\textbf{Mix-Clean}}
& \multicolumn{6}{c}{\textbf{Mix-Both}} \\
\cmidrule(lr){2-7} \cmidrule(l){8-13}
Decoder
& \multicolumn{3}{c}{dWER (\%)$\downarrow$}
& \multicolumn{3}{c}{SpkSim$\uparrow$}
& \multicolumn{3}{c}{dWER (\%)$\downarrow$}
& \multicolumn{3}{c}{SpkSim$\uparrow$} \\
\cmidrule(lr){2-4} \cmidrule(lr){5-7}
\cmidrule(lr){8-10} \cmidrule(l){11-13}
& Oracle & TSE & SS
& Oracle & TSE & SS
& Oracle & TSE & SS
& Oracle & TSE & SS \\
\midrule
L24 voc.
& 0.76 & 1.51 & 1.29
& 0.65 & 0.58 & 0.57
& 0.76 & 3.92 & 3.58
& 0.65 & 0.54 & 0.52 \\
Mel voc.
& 0.28 & $-$ & $-$
& 0.93 & $-$ & $-$
& 0.28 & $-$ & $-$
& 0.93 & $-$ & $-$ \\
CFM + Mel voc.
& 0.48 & 1.22 & 0.85
& 0.88 & 0.86 & 0.86
& 0.60 & 3.93 & 3.65
& 0.82 & 0.77 & 0.76 \\
\bottomrule
\end{tabular}
\end{table}

\end{document}

%% file: math_commands.tex
\usepackage{amsmath,amsfonts,bm}

\def\eqref#1{equation~\ref{#1}}
\def\1{\bm{1}}

\DeclareMathAlphabet{\mathsfit}{\encodingdefault}{\sfdefault}{m}{sl}
\SetMathAlphabet{\mathsfit}{bold}{\encodingdefault}{\sfdefault}{bx}{n}

%% file: iclr2027_conference.bib
@article{bronkhorst2015cocktail,
  title={The cocktail-party problem revisited: early processing and selection of multi-talker speech},
  volume={77},
  ISSN={1943-393X},
  url={http://dx.doi.org/10.3758/s13414-015-0882-9},
  DOI={10.3758/s13414-015-0882-9},
  number={5},
  journal={Attention, Perception, \&amp; Psychophysics},
  publisher={Springer Science and Business Media LLC},
  author={Bronkhorst, Adelbert W.},
  year={2015},
  month=Apr,
  pages={1465–1487} }

@INPROCEEDINGS{leroux2019sdr,
  author={Roux, Jonathan Le and Wisdom, Scott and Erdogan, Hakan and Hershey, John R.},
  booktitle={ICASSP 2019 - 2019 IEEE International Conference on Acoustics, Speech and Signal Processing (ICASSP)}, 
  title={SDR – Half-baked or Well Done?}, 
  year={2019},
  volume={},
  number={},
  pages={626-630},
  doi={10.1109/ICASSP.2019.8683855}}

@INPROCEEDINGS{delcroix2018single,
  author={Delcroix, Marc and Zmolikova, Katerina and Kinoshita, Keisuke and Ogawa, Atsunori and Nakatani, Tomohiro},
  booktitle={2018 IEEE International Conference on Acoustics, Speech and Signal Processing (ICASSP)}, 
  title={Single Channel Target Speaker Extraction and Recognition with Speaker Beam}, 
  year={2018},
  volume={},
  number={},
  pages={5554-5558},
  doi={10.1109/ICASSP.2018.8462661}}

@INPROCEEDINGS{pit,
  author={Yu, Dong and Kolbæk, Morten and Tan, Zheng-Hua and Jensen, Jesper},
  booktitle={2017 IEEE International Conference on Acoustics, Speech and Signal Processing (ICASSP)}, 
  title={Permutation invariant training of deep models for speaker-independent multi-talker speech separation}, 
  year={2017},
  volume={},
  number={},
  pages={241-245},
  doi={10.1109/ICASSP.2017.7952154}}

@ARTICLE{eda,
  author={Horiguchi, Shota and Fujita, Yusuke and Watanabe, Shinji and Xue, Yawen and García, Paola},
  journal={IEEE/ACM Transactions on Audio, Speech, and Language Processing}, 
  title={Encoder-Decoder Based Attractors for End-to-End Neural Diarization}, 
  year={2022},
  volume={30},
  number={},
  pages={1493-1507},
  doi={10.1109/TASLP.2022.3162080}}

@ARTICLE{upit,
  author={Kolbæk, Morten and Yu, Dong and Tan, Zheng-Hua and Jensen, Jesper},
  journal={IEEE/ACM Transactions on Audio, Speech, and Language Processing}, 
  title={Multitalker Speech Separation With Utterance-Level Permutation Invariant Training of Deep Recurrent Neural Networks}, 
  year={2017},
  volume={25},
  number={10},
  pages={1901-1913},
  doi={10.1109/TASLP.2017.2726762}}

@ARTICLE{convtasnet,
  author={Luo, Yi and Mesgarani, Nima},
  journal={IEEE/ACM Transactions on Audio, Speech, and Language Processing}, 
  title={Conv-TasNet: Surpassing Ideal Time–Frequency Magnitude Masking for Speech Separation}, 
  year={2019},
  volume={27},
  number={8},
  pages={1256-1266},
  doi={10.1109/TASLP.2019.2915167}}

@misc{gentse,
      title={GenTSE: Enhancing Target Speaker Extraction via a Coarse-to-Fine Generative Language Model}, 
      author={Haoyang Li and Xuyi Zhuang and Azmat Adnan and Ye Ni and Wei Rao and Shreyas Gopal and Eng Siong Chng and Boon Siew Han and Yuanjin Zheng},
      year={2026},
      eprint={2512.20978},
      archivePrefix={arXiv},
      primaryClass={eess.AS},
      url={https://arxiv.org/abs/2512.20978}, 
}

@misc{unise,
      title={UniSE: A Unified Framework for Decoder-Only Autoregressive LM-Based Speech Enhancement}, 
      author={Haoyin Yan and Chengwei Liu and Shaofei Xue and Xiaotao Liang and Yinghao Liu and Yuxiang Kong and Zheng Xue},
      year={2026},
      eprint={2510.20441},
      archivePrefix={arXiv},
      primaryClass={cs.SD},
      url={https://arxiv.org/abs/2510.20441}, 
}

@misc{llaseg1,
      title={LLaSE-G1: Incentivizing Generalization Capability for LLaMA-based Speech Enhancement}, 
      author={Boyi Kang and Xinfa Zhu and Zihan Zhang and Zhen Ye and Mingshuai Liu and Ziqian Wang and Yike Zhu and Guobin Ma and Jun Chen and Longshuai Xiao and Chao Weng and Wei Xue and Lei Xie},
      year={2025},
      eprint={2503.00493},
      archivePrefix={arXiv},
      primaryClass={eess.AS},
      url={https://arxiv.org/abs/2503.00493}, 
}

@ARTICLE{solospeech,
  author={Wang, Helin and Hai, Jiarui and Yang, Dongchao and Chen, Chen and Li, Kai and Peng, Junyi and Thebaud, Thomas and Moro-Velázquez, Laureano and Villalba, Jesús and Dehak, Najim},
  journal={IEEE Transactions on Audio, Speech and Language Processing}, 
  title={SoloSpeech: Enhancing Intelligibility and Quality in Target Speech Extraction Through a Cascaded Generative Pipeline}, 
  year={2026},
  volume={34},
  number={},
  pages={2408-2420},
  doi={10.1109/TASLPRO.2026.3682073}}

@INPROCEEDINGS{lauratse,
  author={Tang, Beilong and Zeng, Bang and Li, Ming},
  booktitle={2025 IEEE Automatic Speech Recognition and Understanding Workshop (ASRU)}, 
  title={LauraTSE: Target Speaker Extraction using Auto-Regressive Decoder-Only Language Models}, 
  year={2025},
  volume={},
  number={},
  pages={1-8},
  doi={10.1109/ASRU65441.2025.11434620}}

@misc{tselm,
      title={TSELM: Target Speaker Extraction using Discrete Tokens and Language Models}, 
      author={Beilong Tang and Bang Zeng and Ming Li},
      year={2024},
      eprint={2409.07841},
      archivePrefix={arXiv},
      primaryClass={cs.SD},
      url={https://arxiv.org/abs/2409.07841}, 
}

@ARTICLE{usef,
  author={Zeng, Bang and Li, Ming},
  journal={IEEE Transactions on Audio, Speech and Language Processing}, 
  title={USEF-TSE: Universal Speaker Embedding Free Target Speaker Extraction}, 
  year={2025},
  volume={33},
  number={},
  pages={2110-2124},
  doi={10.1109/TASLPRO.2025.3572756}}

@INPROCEEDINGS{sepformer,
  author={Subakan, Cem and Ravanelli, Mirco and Cornell, Samuele and Bronzi, Mirko and Zhong, Jianyuan},
  booktitle={ICASSP 2021 - 2021 IEEE International Conference on Acoustics, Speech and Signal Processing (ICASSP)}, 
  title={Attention Is All You Need In Speech Separation}, 
  year={2021},
  volume={},
  number={},
  pages={21-25},
  doi={10.1109/ICASSP39728.2021.9413901}}

@ARTICLE{tfgridnet,
  author={Wang, Zhong-Qiu and Cornell, Samuele and Choi, Shukjae and Lee, Younglo and Kim, Byeong-Yeol and Watanabe, Shinji},
  journal={IEEE/ACM Transactions on Audio, Speech, and Language Processing}, 
  title={TF-GridNet: Integrating Full- and Sub-Band Modeling for Speech Separation}, 
  year={2023},
  volume={31},
  number={},
  pages={3221-3236},
  doi={10.1109/TASLP.2023.3304482}}

@inproceedings{spex+,
  title     = {{SpEx+: A Complete Time Domain Speaker Extraction Network}},
  author    = {Meng Ge and Chenglin Xu and Longbiao Wang and Eng Siong Chng and Jianwu Dang and Haizhou Li},
  year      = {2020},
  booktitle = {{Interspeech 2020}},
  pages     = {1406--1410},
  doi       = {10.21437/Interspeech.2020-1397},
  issn      = {2958-1796},
}

@INPROCEEDINGS{speakerswap,
  author={Han, Cong and Mesgarani, Nima},
  booktitle={ICASSP 2023 - 2023 IEEE International Conference on Acoustics, Speech and Signal Processing (ICASSP)}, 
  title={Online Binaural Speech Separation Of Moving Speakers With A Wavesplit Network}, 
  year={2023},
  volume={},
  number={},
  pages={1-5},
  doi={10.1109/ICASSP49357.2023.10095695}}

@INPROCEEDINGS{speakerconfusion,
  author={Liu, Kai and Du, Ziqing and Wan, Xucheng and Zhou, Huan},
  booktitle={ICASSP 2023 - 2023 IEEE International Conference on Acoustics, Speech and Signal Processing (ICASSP)}, 
  title={X-SEPFORMER: End-To-End Speaker Extraction Network with Explicit Optimization on Speaker Confusion}, 
  year={2023},
  volume={},
  number={},
  pages={1-5},
  doi={10.1109/ICASSP49357.2023.10095609}}

@inproceedings{targetconfusion,
  title     = {{Target Confusion in End-to-end Speaker Extraction: Analysis and Approaches}},
  author    = {Zifeng Zhao and Dongchao Yang and Rongzhi Gu and Haoran Zhang and Yuexian Zou},
  year      = {2022},
  booktitle = {{Interspeech 2022}},
  pages     = {5333--5337},
  doi       = {10.21437/Interspeech.2022-176},
  issn      = {2958-1796},
}

@misc{wang2026use,
      title={USE: A Unified Model for Universal Sound Separation and Extraction}, 
      author={Hongyu Wang and Chenda Li and Xin Zhou and Shuai Wang and Yanmin Qian},
      year={2025},
      eprint={2512.21215},
      archivePrefix={arXiv},
      primaryClass={eess.AS},
      url={https://arxiv.org/abs/2512.21215}, 
}

@INPROCEEDINGS{chetupalli2024unified,
  author={Chetupalli, Srikanth Raj and Habets, Emanuël A. P.},
  booktitle={2024 18th International Workshop on Acoustic Signal Enhancement (IWAENC)}, 
  title={A Unified Approach to Speaker Separation and Target Speaker Extraction Using Encoder-Decoder Based Attractors}, 
  year={2024},
  volume={},
  number={},
  pages={190-194},
  doi={10.1109/IWAENC61483.2024.10694625}}

@INPROCEEDINGS{saijo2023single,
  author={Saijo, Kohei and Zhang, Wangyou and Wang, Zhong-Qiu and Watanabe, Shinji and Kobayashi, Tetsunori and Ogawa, Tetsuji},
  booktitle={2023 IEEE Automatic Speech Recognition and Understanding Workshop (ASRU)}, 
  title={A Single Speech Enhancement Model Unifying Dereverberation, Denoising, Speaker Counting, Separation, And Extraction}, 
  year={2023},
  volume={},
  number={},
  pages={1-6},
  doi={10.1109/ASRU57964.2023.10389724}}

@INPROCEEDINGS{ochiai2019unified,
  author={Ochiai, Tsubasa and Delcroix, Marc and Kinoshita, Keisuke and Ogawa, Atsunori and Nakatani, Tomohiro},
  booktitle={ICASSP 2019 - 2019 IEEE International Conference on Acoustics, Speech and Signal Processing (ICASSP)}, 
  title={A Unified Framework for Neural Speech Separation and Extraction}, 
  year={2019},
  volume={},
  number={},
  pages={6975-6979},
  doi={10.1109/ICASSP.2019.8683448}}

@INPROCEEDINGS{asai2026geneses,
  author={Asai, Kohei and Nakata, Wataru and Saito, Yuki and Saruwatari, Hiroshi},
  booktitle={ICASSP 2026 - 2026 IEEE International Conference on Acoustics, Speech and Signal Processing (ICASSP)}, 
  title={Geneses: Unified Generative Speech Enhancement and Separation}, 
  year={2026},
  volume={},
  number={},
  pages={22207-22211},
  doi={10.1109/ICASSP55912.2026.11464549}}

@INPROCEEDINGS{tuss,
  author={Saijo, Kohei and Ebbers, Janek and Germain, François G. and Wichern, Gordon and Le Roux, Jonathan},
  booktitle={ICASSP 2025 - 2025 IEEE International Conference on Acoustics, Speech and Signal Processing (ICASSP)}, 
  title={Task-Aware Unified Source Separation}, 
  year={2025},
  volume={},
  number={},
  pages={1-5},
  doi={10.1109/ICASSP49660.2025.10887819}}

@INPROCEEDINGS{slmss,
  author={Li, Tianhua and Li, Chenda and Wang, Wei and Zhou, Xin and Chen, Xihui and Gao, Jianqing and Qian, Yanmin},
  booktitle={ICASSP 2026 - 2026 IEEE International Conference on Acoustics, Speech and Signal Processing (ICASSP)}, 
  title={SLM-SS: Speech Language Model for Generative Speech Separation}, 
  year={2026},
  volume={},
  number={},
  pages={15432-15436},
  doi={10.1109/ICASSP55912.2026.11463173}}

@article{xtfgridnet,
title = {X-TF-GridNet: A time–frequency domain target speaker extraction network with adaptive speaker embedding fusion},
journal = {Information Fusion},
volume = {112},
pages = {102550},
year = {2024},
issn = {1566-2535},
doi = {https://doi.org/10.1016/j.inffus.2024.102550},
url = {https://www.sciencedirect.com/science/article/pii/S1566253524003282},
author = {Fengyuan Hao and Xiaodong Li and Chengshi Zheng}
}

@misc{meanflowtse,
      title={MeanFlow-TSE: One-Step Generative Target Speaker Extraction with Mean Flow}, 
      author={Riki Shimizu and Xilin Jiang and Nima Mesgarani},
      year={2025},
      eprint={2512.18572},
      archivePrefix={arXiv},
      primaryClass={eess.AS},
      url={https://arxiv.org/abs/2512.18572}, 
}

@inproceedings{flowtse,
  title     = {{FlowTSE: Target Speaker Extraction with Flow Matching}},
  author    = {Aviv Navon and Aviv Shamsian and Yael Segal-Feldman and Neta Glazer and Gil Hetz and Joseph Keshet},
  year      = {2025},
  booktitle = {{Interspeech 2025}},
  pages     = {2965--2969},
  doi       = {10.21437/Interspeech.2025-970},
  issn      = {2958-1796},
}

@INPROCEEDINGS{ssltse,
  author={Peng, Junyi and Delcroix, Marc and Ochiai, Tsubasa and Plchot, Oldřich and Araki, Shoko and Černocký, Jan},
  booktitle={ICASSP 2024 - 2024 IEEE International Conference on Acoustics, Speech and Signal Processing (ICASSP)}, 
  title={Target Speech Extraction with Pre-Trained Self-Supervised Learning Models}, 
  year={2024},
  volume={},
  number={},
  pages={10421-10425},
  doi={10.1109/ICASSP48485.2024.10448315}}

@INPROCEEDINGS{mossformer2,
  author={Zhao, Shengkui and Ma, Yukun and Ni, Chongjia and Zhang, Chong and Wang, Hao and Nguyen, Trung Hieu and Zhou, Kun and Yip, Jia Qi and Ng, Dianwen and Ma, Bin},
  booktitle={ICASSP 2024 - 2024 IEEE International Conference on Acoustics, Speech and Signal Processing (ICASSP)}, 
  title={MossFormer2: Combining Transformer and RNN-Free Recurrent Network for Enhanced Time-Domain Monaural Speech Separation}, 
  year={2024},
  volume={},
  number={},
  pages={10356-10360},
  doi={10.1109/ICASSP48485.2024.10445985}}

@article{HuBERT,
  title={{HuBERT}: Self-supervised speech representation learning by masked prediction of hidden units},
  author={Hsu, Wei-Ning and Bolte, Benjamin and Tsai, Yao-Hung Hubert and Lakhotia, Kushal and Salakhutdinov, Ruslan and Mohamed, Abdelrahman},
  journal={IEEE/ACM transactions on audio, speech, and language processing},
  volume={29},
  pages={3451--3460},
  year={2021},
  publisher={IEEE}
}

@article{WavLM,
  title={{WavLM}: Large-scale self-supervised pre-training for full stack speech processing},
  author={Chen, Sanyuan and Wang, Chengyi and Chen, Zhengyang and Wu, Yu and Liu, Shujie and Chen, Zhuo and Li, Jinyu and Kanda, Naoyuki and Yoshioka, Takuya and Xiao, Xiong and others},
  journal={IEEE Journal of Selected Topics in Signal Processing},
  volume={16},
  number={6},
  pages={1505--1518},
  year={2022},
  publisher={IEEE}
}

@inproceedings{takahashi2019recursive,
  title     = {{Recursive Speech Separation for Unknown Number of Speakers}},
  author    = {Naoya Takahashi and Sudarsanam Parthasaarathy and Nabarun Goswami and Yuki Mitsufuji},
  year      = {2019},
  booktitle = {{Interspeech 2019}},
  pages     = {1348--1352},
  doi       = {10.21437/Interspeech.2019-1550},
  issn      = {2958-1796},
}

@article{PASE, 
    title={{PASE: Leveraging the Phonological Prior of WavLM for Low-Hallucination Generative Speech Enhancement}},
    volume={40},
    DOI={10.1609/aaai.v40i39.40562}, 
    number={39}, 
    journal={Proceedings of the AAAI Conference on Artificial Intelligence}, 
    author={Rong, Xiaobin and Hu, Qinwen and Yesilbursa, Mansur and Wojcicki, Kamil and Lu, Jing}, 
    year={2026},
    month={Mar.}, 
    pages={32826-32834} }

@INPROCEEDINGS{septda,
  author={Lee, Younglo and Choi, Shukjae and Kim, Byeong-Yeol and Wang, Zhong-Qiu and Watanabe, Shinji},
  booktitle={ICASSP 2024 - 2024 IEEE International Conference on Acoustics, Speech and Signal Processing (ICASSP)}, 
  title={Boosting Unknown-Number Speaker Separation with Transformer Decoder-Based Attractor}, 
  year={2024},
  volume={},
  number={},
  pages={446-450},
  doi={10.1109/ICASSP48485.2024.10446032}}

@INPROCEEDINGS{fuss,
  author={Wisdom, Scott and Erdogan, Hakan and Ellis, Daniel P. W. and Serizel, Romain and Turpault, Nicolas and Fonseca, Eduardo and Salamon, Justin and Seetharaman, Prem and Hershey, John R.},
  booktitle={ICASSP 2021 - 2021 IEEE International Conference on Acoustics, Speech and Signal Processing (ICASSP)}, 
  title={What’s all the Fuss about Free Universal Sound Separation Data?}, 
  year={2021},
  volume={},
  number={},
  pages={186-190},
  doi={10.1109/ICASSP39728.2021.9414774}}

@inproceedings{superbsg,
    title = "{SUPERB}-{SG}: Enhanced Speech processing Universal {PER}formance Benchmark for Semantic and Generative Capabilities",
    author = "Tsai, Hsiang-Sheng  and
      Chang, Heng-Jui  and
      Huang, Wen-Chin  and
      Huang, Zili  and
      Lakhotia, Kushal  and
      Yang, Shu-wen  and
      Dong, Shuyan  and
      Liu, Andy  and
      Lai, Cheng-I  and
      Shi, Jiatong  and
      Chang, Xuankai  and
      Hall, Phil  and
      Chen, Hsuan-Jui  and
      Li, Shang-Wen  and
      Watanabe, Shinji  and
      Mohamed, Abdelrahman  and
      Lee, Hung-yi",
    editor = "Muresan, Smaranda  and
      Nakov, Preslav  and
      Villavicencio, Aline",
    booktitle = "Proceedings of the 60th Annual Meeting of the Association for Computational Linguistics (Volume 1: Long Papers)",
    month = may,
    year = "2022",
    address = "Dublin, Ireland",
    publisher = "Association for Computational Linguistics",
    url = "https://aclanthology.org/2022.acl-long.580/",
    doi = "10.18653/v1/2022.acl-long.580",
    pages = "8479--8492"
}

@inproceedings{tokensplit,
  title     = {{TokenSplit: Using Discrete Speech Representations for Direct, Refined, and Transcript-Conditioned Speech Separation and Recognition}},
  author    = {Hakan Erdogan and Scott Wisdom and Xuankai Chang and Zalán Borsos and Marco Tagliasacchi and Neil Zeghidour and John R. Hershey},
  year      = {2023},
  booktitle = {{Interspeech 2023}},
  pages     = {3462--3466},
  doi       = {10.21437/Interspeech.2023-2069},
  issn      = {2958-1796},
}

@INPROCEEDINGS{dit,
  author={Peebles, William and Xie, Saining},
  booktitle={2023 IEEE/CVF International Conference on Computer Vision (ICCV)}, 
  title={Scalable Diffusion Models with Transformers}, 
  year={2023},
  volume={},
  number={},
  pages={4172-4182},
  doi={10.1109/ICCV51070.2023.00387}}

@ARTICLE{wavesplit,
  author={Zeghidour, Neil and Grangier, David},
  journal={IEEE/ACM Transactions on Audio, Speech, and Language Processing}, 
  title={Wavesplit: End-to-End Speech Separation by Speaker Clustering}, 
  year={2021},
  volume={29},
  number={},
  pages={2840-2849},
  doi={10.1109/TASLP.2021.3099291}}

@INPROCEEDINGS{librispeech,
  author={Panayotov, Vassil and Chen, Guoguo and Povey, Daniel and Khudanpur, Sanjeev},
  booktitle={2015 IEEE International Conference on Acoustics, Speech and Signal Processing (ICASSP)}, 
  title={Librispeech: An ASR corpus based on public domain audio books}, 
  year={2015},
  volume={},
  number={},
  pages={5206-5210},
  doi={10.1109/ICASSP.2015.7178964}}

@inproceedings{wham,
  title     = {{WHAM!: Extending Speech Separation to Noisy Environments}},
  author    = {Gordon Wichern and Joe Antognini and Michael Flynn and Licheng Richard Zhu and Emmett McQuinn and Dwight Crow and Ethan Manilow and Jonathan Le Roux},
  year      = {2019},
  booktitle = {{Interspeech 2019}},
  pages     = {1368--1372},
  doi       = {10.21437/Interspeech.2019-2821},
  issn      = {2958-1796},
}

@misc{librimix,
      title={LibriMix: An Open-Source Dataset for Generalizable Speech Separation}, 
      author={Joris Cosentino and Manuel Pariente and Samuele Cornell and Antoine Deleforge and Emmanuel Vincent},
      year={2020},
      eprint={2005.11262},
      archivePrefix={arXiv},
      primaryClass={eess.AS},
      url={https://arxiv.org/abs/2005.11262}, 
}

@misc{cohere,
    author       = { Julian Mack and Ekagra Ranjan and Walter Beller-Morales and Bharat Venkitesh and Pierre Richemond },
    title        = { cohere-transcribe-03-2026 (Revision d96e814) },
    year         = 2026,
    url          = { https://huggingface.co/CohereLabs/cohere-transcribe-03-2026 },
    doi          = { 10.57967/hf/8653 },
    publisher    = { Hugging Face }
}

@INPROCEEDINGS{dnsmosp808,
  author={Reddy, Chandan K A and Gopal, Vishak and Cutler, Ross},
  booktitle={ICASSP 2021 - 2021 IEEE International Conference on Acoustics, Speech and Signal Processing (ICASSP)}, 
  title={Dnsmos: A Non-Intrusive Perceptual Objective Speech Quality Metric to Evaluate Noise Suppressors}, 
  year={2021},
  volume={},
  number={},
  pages={6493-6497},
  doi={10.1109/ICASSP39728.2021.9414878}}

@inproceedings{utmos,
  title     = {{UTMOS: UTokyo-SaruLab System for VoiceMOS Challenge 2022}},
  author    = {Takaaki Saeki and Detai Xin and Wataru Nakata and Tomoki Koriyama and Shinnosuke Takamichi and Hiroshi Saruwatari},
  year      = {2022},
  booktitle = {{Interspeech 2022}},
  pages     = {4521--4525},
  doi       = {10.21437/Interspeech.2022-439},
  issn      = {2958-1796},
}

@INPROCEEDINGS{ecapatdnn,
  author={Chen, Zhengyang and Chen, Sanyuan and Wu, Yu and Qian, Yao and Wang, Chengyi and Liu, Shujie and Qian, Yanmin and Zeng, Michael},
  booktitle={ICASSP 2022 - 2022 IEEE International Conference on Acoustics, Speech and Signal Processing (ICASSP)}, 
  title={Large-Scale Self-Supervised Speech Representation Learning for Automatic Speaker Verification}, 
  year={2022},
  volume={},
  number={},
  pages={6147-6151},
  doi={10.1109/ICASSP43922.2022.9747814}}

@INPROCEEDINGS{lps,
  author={Pirklbauer, Jan and Sach, Marvin and Fluyt, Kristoff and Tirry, Wouter and Wardah, Wafaa and Moeller, Sebastian and Fingscheidt, Tim},
  booktitle={Speech Communication; 15th ITG Conference}, 
  title={Evaluation Metrics for Generative Speech Enhancement Methods: Issues and Perspectives}, 
  year={2023},
  volume={},
  number={},
  pages={265-269},
  doi={10.30420/456164052}}

@inproceedings{sbs,
  title     = {{SpeechBERTScore: Reference-Aware Automatic Evaluation of Speech Generation Leveraging NLP Evaluation Metrics}},
  author    = {Takaaki Saeki and Soumi Maiti and Shinnosuke Takamichi and Shinji Watanabe and Hiroshi Saruwatari},
  year      = {2024},
  booktitle = {{Interspeech 2024}},
  pages     = {4943--4947},
  doi       = {10.21437/Interspeech.2024-1508},
  issn      = {2958-1796},
}

@misc{sense,
      title={SenSE: Semantic-Aware High-Fidelity Universal Speech Enhancement}, 
      author={Xingchen Li and Hanke Xie and Ziqian Wang and Zihan Zhang and Longshuai Xiao and Shuai Wang and Lei Xie},
      year={2026},
      eprint={2509.24708},
      archivePrefix={arXiv},
      primaryClass={eess.AS},
      url={https://arxiv.org/abs/2509.24708}, 
}

@misc{stupase,
      title={StuPASE: Towards Low-Hallucination Studio-Quality Generative Speech Enhancement}, 
      author={Xiaobin Rong and Jun Gao and Zheng Wang and Mansur Yesilbursa and Kamil Wojcicki and Jing Lu},
      year={2026},
      eprint={2603.09234},
      archivePrefix={arXiv},
      primaryClass={eess.AS},
      url={https://arxiv.org/abs/2603.09234}, 
}

@misc{vocos,
      title={Vocos: Closing the gap between time-domain and Fourier-based neural vocoders for high-quality audio synthesis}, 
      author={Hubert Siuzdak},
      year={2024},
      eprint={2306.00814},
      archivePrefix={arXiv},
      primaryClass={cs.SD},
      url={https://arxiv.org/abs/2306.00814}, 
}

@inproceedings{metis,
 author = {Wang, Yuancheng and Zheng, Jiachen and Zhang, Junan and Zhang, Xueyao and Liao, Huan and Wu, Zhizheng},
 booktitle = {Advances in Neural Information Processing Systems},
 doi = {10.52202/085713-4381},
 editor = {D. Belgrave and C. Zhang and H. Lin and R. Pascanu and P. Koniusz and M. Ghassemi and N. Chen},
 pages = {131615--131645},
 publisher = {Curran Associates, Inc.},
 title = {Metis: A Foundation Speech Generation Model with Masked Generative Pre-training},
 url = {https://proceedings.neurips.cc/paper_files/paper/2025/file/be8987a75afeeadfa65007cf7ee25de0-Paper-Conference.pdf},
 volume = {38, Main Conference},
 year = {2025}
}

@INPROCEEDINGS{postolache2024generalized,
  author={Postolache, Emilian and Mariani, Giorgio and Cosmo, Luca and Benetos, Emmanouil and Rodolà, Emanuele},
  booktitle={ICASSP 2024 - 2024 IEEE International Conference on Acoustics, Speech and Signal Processing (ICASSP)}, 
  title={Generalized Multi-Source Inference for Text Conditioned Music Diffusion Models}, 
  year={2024},
  volume={},
  number={},
  pages={6980-6984},
  doi={10.1109/ICASSP48485.2024.10447122}}

@inproceedings{f5tts,
    title = "F5-{TTS}: A Fairytaler that Fakes Fluent and Faithful Speech with Flow Matching",
    author = "Chen, Yushen  and
      Niu, Zhikang  and
      Ma, Ziyang  and
      Deng, Keqi  and
      Wang, Chunhui  and
      Zhao, Jian  and
      Yu, Kai  and
      Chen, Xie",
    editor = "Che, Wanxiang  and
      Nabende, Joyce  and
      Shutova, Ekaterina  and
      Pilehvar, Mohammad Taher",
    booktitle = "Proceedings of the 63rd Annual Meeting of the Association for Computational Linguistics (Volume 1: Long Papers)",
    month = jul,
    year = "2025",
    address = "Vienna, Austria",
    publisher = "Association for Computational Linguistics",
    url = "https://aclanthology.org/2025.acl-long.313/",
    doi = "10.18653/v1/2025.acl-long.313",
    pages = "6255--6271",
    ISBN = "979-8-89176-251-0"
}

@inproceedings{Comparative_layerwise_SSL_analysis,
  title={Comparative layer-wise analysis of self-supervised speech models},
  author={Pasad, Ankita and Shi, Bowen and Livescu, Karen},
  booktitle={ICASSP 2023-2023 IEEE International Conference on Acoustics, Speech and Signal Processing (ICASSP)},
  pages={1--5},
  year={2023},
  organization={IEEE}
}

@inproceedings{echoset,
 author = {Xu, Mohan and Li, Kai and Chen, Guo and Hu, Xiaolin},
 booktitle = {International Conference on Learning Representations},
 editor = {Y. Yue and A. Garg and N. Peng and F. Sha and R. Yu},
 pages = {70205--70222},
 title = {TIGER: Time-frequency Interleaved Gain Extraction and Reconstruction for Efficient Speech Separation},
 url = {https://proceedings.iclr.cc/paper_files/paper/2025/file/af790b7ae573771689438bbcfc5933fe-Paper-Conference.pdf},
 volume = {2025},
 year = {2025}
}

@INPROCEEDINGS{ko2017rir,
  author={Ko, Tom and Peddinti, Vijayaditya and Povey, Daniel and Seltzer, Michael L. and Khudanpur, Sanjeev},
  booktitle={2017 IEEE International Conference on Acoustics, Speech and Signal Processing (ICASSP)}, 
  title={A study on data augmentation of reverberant speech for robust speech recognition}, 
  year={2017},
  volume={},
  number={},
  pages={5220-5224},
  doi={10.1109/ICASSP.2017.7953152}}

@ARTICLE{bsrnn,
  author={Luo, Yi and Yu, Jianwei},
  journal={IEEE/ACM Transactions on Audio, Speech, and Language Processing}, 
  title={Music Source Separation With Band-Split RNN}, 
  year={2023},
  volume={31},
  number={},
  pages={1893-1901},
  doi={10.1109/TASLP.2023.3271145}}
